\documentclass[sigconf,screen,nonacm,balance=false]{acmart}

\copyrightyear{2027}
\acmYear{2027}
\setcopyright{cc}
\setcctype{by-nc-nd}
\acmConference[CHI '27]{Proceedings of the 2027 CHI Conference on Human Factors in Computing Systems}{May 10--14, 2027}{Pittsburgh, PA, USA}
\acmBooktitle{Proceedings of the 2027 CHI Conference on Human Factors in Computing Systems (CHI '27), May 10--14, 2027, Pittsburgh, PA, USA}
\acmDOI{10.1145/3856830.3876653}
\acmISBN{979-8-4007-3071-9/2027/05}

\usepackage{booktabs}
\usepackage{array}
\usepackage{graphicx}
\usepackage{float}
\usepackage{microtype}
\usepackage{placeins}
\usepackage{flafter}
\graphicspath{{figures/}}
\providecommand{\tightlist}{%
  \setlength{\itemsep}{0pt}\setlength{\parskip}{0pt}}

\begin{document}

\title[Beyond Training the Child: Everyday Fairness in Children's Conflicts]{Beyond Training the Child: A Scoping Review and Interview Study of Everyday Fairness in Children's Conflict Technologies}

\author{Jiangtao Gong}
\authornote{Corresponding author.}
\affiliation{\institution{Shanghai Jiao Tong University}\city{Shanghai}\country{China}}
\email{gongjiangtao2@gmail.com}

\author{Yuhan Zhou}
\affiliation{\institution{Shanghai Jiao Tong University}\city{Shanghai}\country{China}}
\email{yuhanchoww@gmail.com}

\author{Yuxuan Weng}
\affiliation{\institution{Shanghai Jiao Tong University}\city{Shanghai}\country{China}}
\email{15111919657@163.com}

\author{Jiaxuan Li}
\affiliation{\institution{Shanghai Jiao Tong University}\city{Shanghai}\country{China}}
\email{jessielee2007@163.com}

\author{Siling Guo}
\affiliation{\institution{University of California, Irvine}\city{Irvine}\state{California}\country{United States}}
\email{silingg1@uci.edu}

\author{Kaixing Zhao}
\affiliation{\department{School of Software}\institution{Northwestern Polytechnical University}\city{Xi'an}\country{China}}
\email{kaixing.zhao@nwpu.edu.cn}

\author{Xin Tong}
\affiliation{\institution{The Hong Kong University of Science and Technology (Guangzhou)}\city{Guangzhou}\country{China}}
\email{xint@hkust-gz.edu.cn}

\author{Xi Chen}
\affiliation{\institution{East China Normal University}\city{Shanghai}\country{China}}
\email{xchen@psy.ecnu.edu.cn}

\renewcommand{\shortauthors}{Gong, Zhou, Weng, Li, Guo, Zhao, Tong, and Chen}

\begin{abstract}

Children experience unfairness in how conflicts are handled: who is heard, who may decide, and how blame and repair are assigned. We introduce a six-issue fairness framework for analyzing unfair treatment and guiding conflict-support design. A scoping review of 221 peer-reviewed reports (213 study or project families) identifies allocation, procedure, jurisdiction, accountability, autonomy, and recognition. Interviews with 75 participants in mainland China examine 68 retrospectively described events, including seven same-event child--caregiver pairs. The cases show how fairness issues overlap, shift, and arise through adult intervention. We apply the framework to reported conflicts and derive three design propositions for fairness-aware conflict support, connecting disputed issues to their sources, authorized support, and proportionate records across an event.

\end{abstract}



\maketitle

\section{Introduction}\label{introduction}

Social and emotional learning (SEL) helps children recognize emotions, understand other perspectives, regulate reactions, and resolve disagreements. These abilities support learning, relationships, and well-being \citep{ref034}. HCI researchers have built serious games, mobile applications, conversational agents, and social robots that support learning and rehearsal of these skills \citep{ref030,ref050,ref026}.

Everyday conflict tests a child\textquotesingle s ability to choose a response and raises questions about fair treatment. Children and adults may disagree about what happened, who was responsible, whether a decision was legitimate, and what response would be fair. We use \textbf{everyday fairness} to mean a participant\textquotesingle s situated concern about how people should be treated in a particular relationship \citep{ref063,ref055,ref043}. The term identifies what remains disputed and whose treatment is at stake without presuming a single correct outcome.

We focus on ages 6--9, when children enter wider peer groups and encounter more school rules and adult authority. During these years, their reasoning about equality, intention, responsibility, personal choice, and legitimate authority becomes more differentiated \citep{ref020,ref006,ref063,ref076}. Children become better able to explain why treatment seems wrong, while adults retain substantial duties of care and decision-making power.

Many existing HCI and educational technologies support \textbf{children\textquotesingle s skill learning and practice} through activities such as rehearsing responses and discussing emotions. When a system stores an account, summarizes a report, or sends information to another adult, it also affects how a real conflict is represented. Accountable-systems research calls for traceable sources, opportunities to challenge information, and clear authority for consequential action \citep{ref028,ref037,ref001}. The design question is how these requirements apply when children and adults supply different information and hold different responsibilities in one conflict.

We synthesize six fairness issues to connect what participants experience as unfair with how a conflict is handled. We examine how these concerns coexist and change across reported events, then apply the distinctions to conflict-support design.

\begin{figure*}[t]
\centering
\includegraphics[width=\linewidth]{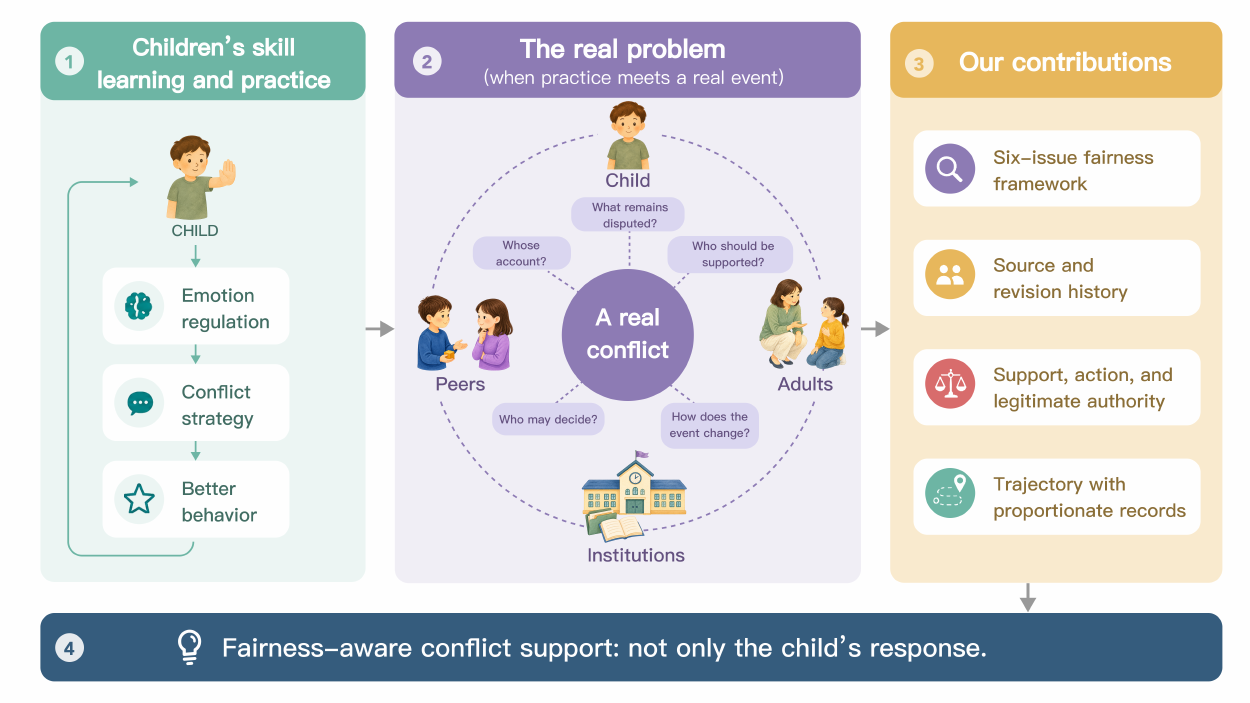}
\caption{The two studies connect children\textquotesingle s skill learning and practice to fairness-aware conflict support for multi-stakeholder conflict events.}
\Description{Three-part overview moving from children\textquotesingle s skill learning and practice, through a multi-stakeholder real conflict, to the six-issue fairness framework and design propositions.}
\label{fig:1}
\end{figure*}

This study asks: \textbf{How should technologies support everyday fairness when children\textquotesingle s interpersonal conflicts involve several perspectives, adult intervention, and possible consequences?} Fig.~\ref{fig:1} summarizes how the two studies address this question.

We divide this overarching question into three research questions:

\begin{enumerate}
\def\labelenumi{\arabic{enumi}.}
\tightlist
\item
  \textbf{RQ1:} What fairness issues recur in research on children\textquotesingle s interpersonal conflict, and how do existing technologies represent them?
\item
  \textbf{RQ2:} How do children, caregivers, and teachers describe fairness issues in their accounts of conflict and its handling?
\item
  \textbf{RQ3:} How should conflict-support technologies connect fairness issues to evidence, authority, and action?
\end{enumerate}

Study 1 synthesizes 221 peer-reviewed reports to identify recurring fairness issues and map educational and technological support. We use \textbf{direct-conflict technologies} as an operational review category: interactive systems explicitly supporting children\textquotesingle s understanding, practice, assessment, or handling of interpersonal conflict. Study 2 examines retrospective accounts from children, caregivers, and school professionals in mainland China. It studies the practices future technologies would encounter. The two studies inform the design propositions for RQ3.

This paper makes three contributions:

\begin{enumerate}
\def\labelenumi{\arabic{enumi}.}
\tightlist
\item
  The \textbf{six-issue fairness framework} for analyzing unfair treatment in conflict handling. It locates unfairness in how a conflict is handled, not only in what is distributed. The framework connects established justice concepts with jurisdiction, accountability, and autonomy, treating the issues as properties of an event. Its definitions and boundaries connect concerns studied separately and support analysis of several issues within one event. The accompanying technology map identifies which concerns existing support addresses.
\item
  The \textbf{dynamic properties of the six fairness issues}. Reported cases show that adult intervention can create a new fairness issue while addressing an existing quarrel. Study 2 explains how issues overlap, shift, and arise through intervention.
\item
  Three operational \textbf{design propositions for fairness-aware conflict support}. The propositions connect each fairness issue to its source and revision history; support, action, and legitimate authority; and the trajectory with proportionate records.
\end{enumerate}

\section{Related Work}\label{related-work}

\subsection{Interpersonal conflict makes everyday fairness visible}\label{interpersonal-conflict-makes-everyday-fairness-visible}

Children form expectations about sharing, harm, rules, choice, and authority before they can state a general theory of justice. Resource-allocation research traces their responses to inequality and variation across societies \citep{ref020,ref006}. Social-domain theory shows that children distinguish moral concerns, social conventions, personal choice, relationships, and the legitimate reach of authority \citep{ref063,ref076}. These traditions direct attention to the particular aspect of treatment under dispute.

Interpersonal conflict makes these expectations observable. Sibling and peer-conflict research documents how children and adults reason about blame, mediation, apology, and repair \citep{ref057,ref055}. Child-participation research distinguishes having a view from receiving the space, audience, influence, and support needed for that view to matter \citep{ref043}. Adult responses communicate whose account counts and which authority is legitimate.

\subsection{Children\textquotesingle s interpersonal conflict spans homes, schools, and multiple responsible actors}\label{childrens-interpersonal-conflict-spans-homes-schools-and-multiple-responsible-actors}

Adult mediation is already an intervention in the relationship, not simply an external verdict. Research on sibling disputes examines how parents\textquotesingle{} responses shape negotiation, and mediation studies examine children\textquotesingle s participation in reaching a resolution \citep{ref057,ref062,ref065}. These studies motivate attention to what adults do within a conflict and to the opportunities children have to respond.

HCI studies show why accounts from different roles require separate attention. In child mental-health screening, parents and professionals describe both shared and distinct concerns \citep{ref035}. Child-welfare professionals contribute contextual knowledge while working within institutional constraints \citep{ref039}. In these adjacent settings, the studies distinguish who supplies information, who interprets it, and who has responsibility to act. Our interviews examine these roles within conflict accounts.

\subsection{SEL and HCI technologies support children\textquotesingle s skill learning and practice}\label{sel-and-hci-technologies-support-childrens-skill-learning-and-practice}

Social-information-processing models describe children\textquotesingle s social responses as cycles of cue encoding, intent interpretation, goal formation, and response selection \citep{ref015,ref017}. Emotion operates throughout the cycle, including before children make a judgment \citep{ref042}. These theories yield teachable targets such as emotion regulation, perspective taking, social problem solving, and conflict negotiation. SEL curricula, conflict-resolution programs, and family interventions show that children and adults can learn more constructive expression, negotiation, and reflection practices \citep{ref032,ref034,ref062,ref065}.

Existing work provides concrete models of technology-supported learning. A serious game rehearses interpersonal-conflict decisions, RegnaTales addresses aggression through mobile play, and Superhero Zip supports socioemotional learning through conversation \citep{ref030,ref050,ref026}. Slov\'{a}k and Fitzpatrick\textquotesingle s HCI review connects educational SEL research to technology design, including reflection, practice, and transfer into everyday situations \citep{ref089}. A review of digital emotion-regulation interventions for ages 8--14 synthesizes efficacy, feasibility, and acceptability across games, biofeedback, and immersive media \citep{ref085}. These reviews organize evidence around learning, practice, and intervention outcomes. Garrard and Lipsey\textquotesingle s meta-analysis of conflict-resolution education reports a smaller effect on antisocial behavior in middle childhood (.06) than across students overall (.26) \citep{ref091}. This age variation makes the conditions of support for younger children important to examine. Our review asks how a conflict is handled: whose account is heard, who may decide, and how responsibility and repair are assigned. The six-issue fairness framework connects these questions to the unfair treatment under dispute.

\subsection{Consequential event handling requires source, revision, and legitimate authority}\label{consequential-event-handling-requires-source-revision-and-legitimate-authority}

Accountable interactive systems should let people understand the basis of system behavior and anticipate its consequences \citep{ref005,ref074}. Contestability requires affected people to inspect a judgment\textquotesingle s basis, object, supply evidence, and trigger review or correction \citep{ref028,ref001,ref081}. Data-annotation research shows that category definitions and the treatment of disagreement affect what a dataset represents \citep{ref037}. These requirements apply when child-conflict technologies turn interpersonal accounts into records that influence later actions.

We call systems that help people examine what remains disputed, connect claims to their sources, and separate system support from legitimate authority \textbf{fairness-aware conflict support}. Explainability asks why a system produced a judgment; contestability asks how affected people can challenge it. Fairness-aware conflict support also asks what that judgment may trigger: a prompt, notification, review, record, or repair process.

These studies leave open how a system should connect sources, revision, and legitimate authority across a changing child-conflict event. Participatory design concerns children\textquotesingle s involvement in creating technology; handling a contested event also requires rules for correcting its record after deployment. Human review needs clear permissions for what a child, caregiver, teacher, or administrator may add, pause, decide, or override.

\section{Research Design}\label{research-design}

\subsection{Overall design and methodological rationale}\label{overall-design-and-methodological-rationale}

We use a parallel multi-study design. Study 1 answers \textbf{RQ1} by mapping fairness issues and existing educational and technological support. Study 2 answers \textbf{RQ2} through participants\textquotesingle{} retrospective accounts. Data collection and Study 2\textquotesingle s open analysis were independent; a subsequent deductive pass applied the Study 1 issues. The interview findings identify conditions and constraints for future support. The synthesis answers \textbf{RQ3} through explicit design reasoning, with legal and institutional premises recorded separately (\ref{app:fairness-traceability}).

\subsection{Study 1: scoping review}\label{study-1-scoping-review}

\subsubsection{Scope and eligibility}\label{scope-and-eligibility}

Study 1 is a scoping review of research on children\textquotesingle s interpersonal conflict and how that research represents fairness issues, adult or educational support, and interactive technologies. We combine conflict and mediation accounts with education and technology evaluations to map disputed issues and support, following PRISMA-ScR and PRISMA-S \citep{ref071,ref056}. One eligible publication is one report; a study or project family links reports from the same underlying work. The supplement provides search protocols and queries, codebooks, evidence registries, and validation records; Table S20 maps the 22 PRISMA-ScR reporting items to these materials and the manuscript.

The core population is typically developing children aged 6--9 in peer, sibling, parent--child, or teacher--student conflict. Studies directly covering the core ages serve as core evidence; mixed-age studies that include ages 6--9 without separable results support applicability and mechanism analysis. Eligible publications are peer-reviewed journal or conference papers with identifiable research questions, methods, and results. Statistical significance and intervention success do not affect eligibility. Clinical or diagnosis-based samples are eligible only when outcomes for typically developing children can be separated.

\subsubsection{Search, screening, and final corpus}\label{search-screening-and-final-corpus}

We searched ERIC, APA PsycINFO, Scopus, the ACM Digital Library, and IEEE Xplore. OpenAlex, reference chasing, and publication pages supported verification. Strategies combined child and population terms with interpersonal-conflict terms and route-specific fairness, adult-support, SEL, or technology terms. For example, the retained Scopus peer-conflict strategy used the following groups in titles, abstracts, and keywords, with exclusions and publication-year limits retained in Table S1a:

\begin{quote}
(child* OR ``elementary school'' OR ``primary school'' OR ``school age child'' OR ``school-aged child'' OR kindergarten OR ``first grade'' OR ``second grade'' OR ``third grade'' OR ``fourth grade'' OR ``grade 1'' OR ``grade 2'' OR ``grade 3'' OR ``grade 4'') AND (``peer conflict'' OR ``peer disagreement'' OR ``peer dispute'' OR ``classmate conflict'') AND (fairness OR unfair* OR ``perceived unfairness'' OR ``unfair treatment'' OR equality OR ``equality goal'' OR ``principles of justice'' OR ``inequity aversion'' OR ``distributive justice'' OR ``procedural justice'')
\end{quote}

Table S1 reports route counts; S1a gives the example above, and S1b points to the complete retained strategies for 55 database routes. The relationship-conflict searches took place on 27 July and 2 August 2026. Documentation for the broad routes is dated 24--25 August 2026; individual search-day timestamps were not retained (Table S1b). Tables S2--S3 report exclusions and identity linkage. We checked PRESS elements internally without independent information-specialist review.

\begin{figure*}[t]
\centering
\includegraphics[width=.98\linewidth,height=.80\textheight,keepaspectratio]{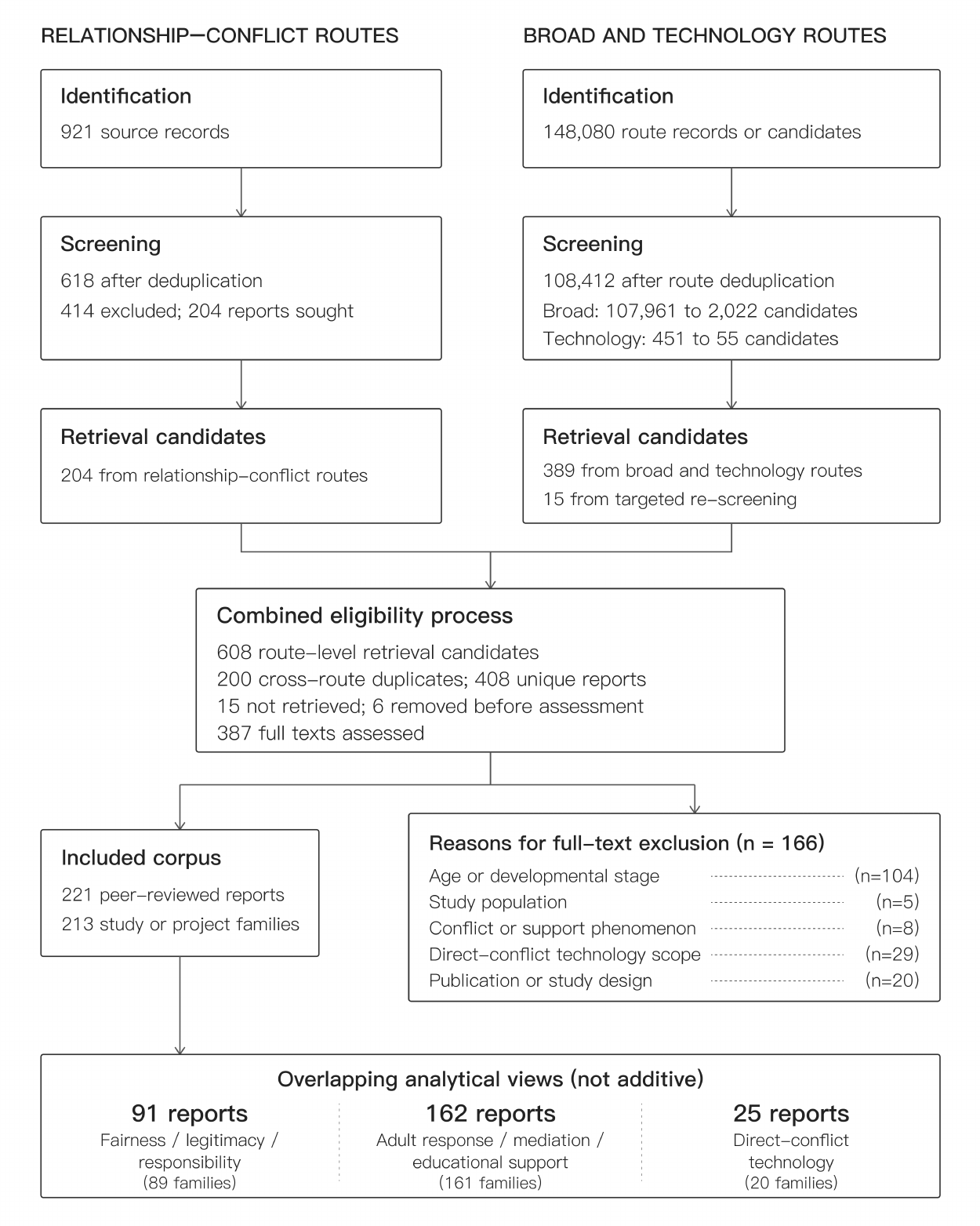}
\caption{Selection of 221 peer-reviewed reports and their overlapping analytical views. Six included reports provide contextual evidence outside the three views. Detailed search, screening, audit, and identity-linkage counts are reported in Tables S1--S3 and S18.}
\Description{Relationship-conflict searches identified 921 source records; broad and technology-focused searches identified 148,080 route records or candidates. Screening across these programs yielded 608 route-level retrieval candidates. Removing 200 cross-route duplicates left 408 unique candidate reports. Fifteen full texts were not retrieved, and six duplicate or publication-status records were removed before assessment. Of 387 reports assessed, 166 were excluded and 221 were included, representing 213 study or project families. The overlapping fairness, adult-response or educational-support, and direct-conflict technology views contain 91, 162, and 25 reports, respectively. Six included reports lie outside the three views.}
\label{fig:2}
\end{figure*}

The relationship-conflict, broad, and technology-focused searches followed one review protocol and used the same population, conflict-phenomenon, and publication criteria. The technology-function criterion applied only to the direct-conflict technology view. Fig.~\ref{fig:2} summarizes the combined selection process and the overlapping analytical views; Tables S1--S3 and S18 report the route-level screening, identity linkage, and audit details.

Two machine-assisted title/abstract passes screened 1,897 broad-route candidates. After identity linkage, two reviewers independently screened all 477 novel records retained by at least one pass. They agreed on 81.8\% of decisions (Gwet\textquotesingle s AC1=.643); the lead reviewer adjudicated disagreements. The human screen retained 209 records for retrieval. Both reviewers also excluded all 60 machine-negative records audited across four rank bands. Every included report underwent human full-text eligibility assessment.

Under the final eligibility criteria, which admit studies of children\textquotesingle s own conflict strategies, Reviewer B re-screened 174 targeted machine-negative records and retained 15. Thirteen retrieved reports received independent full-text review by Reviewers A and B: 12 decisions agreed (92.3\%; AC1=.888), and adjudication yielded 11 inclusions and two age exclusions. Two reports remained unavailable. A source check identified the VR4Parenting report as a study protocol without results, ineligible under the publication-design criterion; Table S18 documents this exclusion and the 1,165 records without individual human screening.

The search programs, including the targeted re-screening, produced 608 route-level retrieval candidates. Removing 200 cross-route duplicates left 408 unique candidate reports. Fifteen full texts were unavailable, and six duplicate or publication-status records were removed before assessment. Overall, 387 reports completed full-text assessment. A 194-report stratum within these assessments received independent paired eligibility review; 187 had valid paired judgments. Reviewers agreed on 174 (93.0\%; AC1=.861); the lead reviewer adjudicated 13 disagreements and resolved seven file anomalies against verified sources. Across all 387 assessments, 166 reports were excluded for age or developmental stage (104), study population (5), target conflict or support phenomenon (8), direct-conflict technology scope (29), or publication or study design (20). The final corpus contains 221 peer-reviewed reports linked to 213 study or project families, organized into three overlapping analytical views: fairness (91 reports; 89 families), adult response or educational support (162 reports; 161 families), and direct-conflict technology (25 reports; 20 families). Six of the included reports provide contextual evidence on children's interpersonal conflict outside these three focused views (Table S3).

The direct-conflict technology view includes interactive games, simulations, assessments, and robots with explicit conflict-support functions. A general classroom-management dashboard or one-way incident log does not qualify solely by storing behavior data. ``Direct'' denotes a conflict-support function and includes preparation or simulation. Examples include a serious game for practicing conflict decisions [\citealp{ref030},~\texttt{L-040}] and a robot supporting an object-possession dispute [\citealp{ref060},~\texttt{L-092}].

\subsubsection{Synthesis, coding, and quality control}\label{synthesis-coding-and-quality-control}

We coded three kinds of evidence. First, we developed the six issues through iterative, theory-informed comparison of what the reviewed accounts disputed. We compared five- and six-object groupings, separating the disputed object from judgment principles and emotional or relational consequences. Boundary comparisons distinguished how a decision was made from who had authority to make it, and responsibility from personal control and relational standing. We synthesized social-domain and justice concepts through this comparison. Table S4a explains the development and subsequent checks. All 91 fairness-view reports received six-issue coverage coding: 55 formed the development and evaluation-source subset, and 36 contributed subsequent coverage counts. Three trained reviewers checked 60 deliberately difficult excerpts, with disagreement adjudication used to correct evidence links. Later coverage coding used the same definitions, an open residual code, independent subset review, and centralized adjudication.

Second, we traced how structured educational projects connected their activities to expected outcomes. We call this connection the intervention logic chain \citep{ref025,ref045}. We multi-coded outcomes as ability or understanding, behavior-related outcomes, and relational or legitimacy consequences. Each behavior-related report received one most-direct evidence source. The four mutually exclusive sources were elicited action, scale or informant report, natural interaction without a specific conflict, and direct observation or event records of natural conflict. We recorded follow-up duration and transfer scope separately.

Third, we coded the 25 direct-conflict technology reports for event coupling, primary change target, primary timing, research role, and outcome setting, alongside seven event-governance functions: source traceability, observation--inference separation, uncertainty, child input or challenge, revision history, human authority, and access or propagation. Two reviewers independently coded the original governance sample; L-204 received separate review and adjudication against its full text. Table S6b gives function definitions, the complete matrix, and sample-reconciliation details.

Machine assistance supported record processing, screening, source location, linkage, and candidate extraction. Retained screening logs identify GPT-5.6-sol via Codex v0.149.1 with medium reasoning effort. Both passes used the initial machine codebook; the final human criteria added an explicit eligibility path for children\textquotesingle s own conflict strategies. Comparing the machine decisions with the two reviewers\textquotesingle{} independent judgments gave 47.8--53.5\% agreement within the selected 477-record escalation pool. Against final human title/abstract decisions, the two passes retained 224 and 206 additional records and missed 14 and 12 human-retained records; the other pass recovered each of these within the pool. The additional retentions were resolved by human screening and did not affect final inclusion. Machine--human agreement on 175 technology-governance cells was 96.0\% with Reviewer A and 97.7\% with Reviewer B; these comparisons differ from the human--human agreement reported in Section~\ref{technology-reports-rarely-describe-how-an-event-record-can-be-checked-or-corrected}. Table S18 gives coefficients, marginals, rule differences, and selection limits for each task. The lead reviewer adjudicated disagreements and verified the fields extracted for the 11 added reports against their full texts. All evidence traces to stable \texttt{L-} identifiers and full-text locations.

\subsection{Study 2: research context in mainland China}\label{study-2-research-context-in-mainland-china}

Study 2 took place in mainland China, where parents hold primary responsibility for family education and teachers hold formal authority to manage classrooms and misconduct. Schools and families must communicate, respect children\textquotesingle s dignity, and support their participation \citep{ref068}. Young Chinese children nevertheless judge authority differently across people, issues, and settings \citep{ref076}. This context shapes the meaning of compliance, refusal, teacher referral, and family contact in the interviews.

Each primary-school class has a homeroom teacher (\emph{banzhuren}) responsible for order, safety, conduct, subject-teacher coordination, and family contact \citep{ref046}. In 2024, Chinese primary schools averaged 38.6 pupils per class; our participants reported groups of 6--56 \citep{ref048}. A two-child dispute can thus reach an adult who is simultaneously teaching, supervising, documenting, and communicating with families. This workload helps explain rapid containment, delegation, delayed inquiry, and escalation.

Home--school communication combines teacher authority with growing parental scrutiny. Some urban families readily question professional decisions \citep{ref022}, and class messaging puts teachers in direct contact with many families. A CHI study of 210 Chinese home--school chat groups found negative feedback, privacy concerns, and pressure on teachers\textquotesingle{} work--life boundaries \citep{ref021}. Formal rules also let parents complain about educational discipline and appeal school decisions \citep{ref047}. These conditions make fact checking, careful wording, evidence preservation, and handoff consequential.

A teacher may consider both a child\textquotesingle s treatment and a parent\textquotesingle s later response; a caregiver may reopen a school event; and a homeroom teacher may inherit an incident they did not witness. Mainland China\textquotesingle s cultural and institutional variation limits these data to contextual interpretation rather than cross-national comparison.

\subsection{Study 2: participants and recruitment}\label{study-2-participants-and-recruitment}

Study 2 comprises 74 interviews with 75 people: 24 children aged 6--9 in 23 sessions, 26 caregivers, and 25 school professionals. One session jointly interviewed two sisters about their shared conflict. Eleven families supplied both caregiver and child material. Recruitment and interviewing took place in August 2026. Online notices reached cities across mainland China, including Beijing, Shanghai, and Guangzhou. Paper posters in shopping malls recruited mainly in Shanghai and Nanjing. Participants contacted the team themselves. Some children were introduced through mutual contacts. Interviewers did not hold a teaching or disciplinary role for participating children. We aimed for about 25 sessions in each role group. Recruitment ended when all groups approached that target and the main event structures recurred across interviews.

\begin{table*}[t]
\caption{Study 2 participant background and interview focus (\emph{N} = 74 interviews).}
\label{tab:participant-background}
\Description{Three participant groups are compared by background and interview focus: children, caregivers, and school professionals. Children describe their own conflicts and preferred handling; caregivers describe household trajectories and adult action; school professionals describe fact checking, rules, and handoff.}
\begin{tabular}{@{}>{\raggedright\arraybackslash}p{0.20\linewidth}>{\raggedright\arraybackslash}p{0.46\linewidth}>{\raggedright\arraybackslash}p{0.25\linewidth}@{}}
\toprule\noalign{}
Group (n) & Background relevant to interpretation & Interview focus \\
\midrule\noalign{}
Children, ages 6--9 (24 in 23 sessions) & Grades 1--4; 17 girls and 7 boys; 12 children from 11 families with a participating caregiver & Own account and preferred handling \\
\addlinespace[2pt]
Parents/caregivers (26) & 20 mothers, 4 fathers, and 2 adult sisters; 25 reported ages 23--43 (mean 33.9, median 34) & Household trajectory and adult action \\
\addlinespace[2pt]
School professionals (25) & 21 public-school, 3 private-school, and 1 language-center professional; experience from trainee status to 31 years & Fact checking, rules, and handoff \\
\bottomrule
\end{tabular}
\end{table*}

Caregivers had provided direct care to a child aged 6--9 on at least three days per week for the preceding six months and could recount an everyday conflict. The caregiver ledger\textquotesingle s focal-child gender field was coded female in 13 records and male in 13; one female-coded record concerned two sisters. Reported family arrangements included only-child and multi-child households, grandparent involvement, older-sibling care, and parents who traveled or lived away for work. School participants included homeroom and subject teachers as well as psychology, moral-education, substitute-supervision, and language-education roles; 16 held a homeroom or deputy-homeroom role. Reported class or group sizes ranged from 6 to 56 (24 of 25 reported). Supplementary Table S15 gives the publication-safe aggregate profile.

School professionals had worked regularly with the age group for at least one semester during the preceding year and had directly observed or handled such a conflict. School-professional interviews also used the preceding year as an event-recall window, prioritizing recent, clearly remembered incidents. Child participation required written parental permission and the child\textquotesingle s continuing oral assent. We invited only non-severe, retrospectively appropriate events, and did not solicit abuse, self-harm, sexual content, or incidents under active investigation.

\subsection{Study 2: interview procedure}\label{study-2-interview-procedure}

Three HCI researchers, all undergraduate or graduate students, conducted semi-structured interviews. Two researchers conducted the child interviews in separate interviewer-led groups, termed the first and second batches below. Adult interviews were planned for 30--45 minutes and child interviews for 10--15 minutes; actual child recordings varied and could be longer. Eighteen of 23 child sessions and 21 of 26 caregiver sessions were online; five sessions in each group were in person. One child session involved two sisters. Online interviews used Tencent Meeting, with audio-only recording reported for the second batch. Compensation was scaled to interview duration: RMB 30--50 for about 30 minutes in most sessions and RMB 15--30 in the first child-interview group, with equal-value gifts for children. The institutional ethics committee approved both arrangements.

Interviewers asked each participant to recount a concrete conflict, describe what mattered, and consider what they wished had happened differently. Caregiver interviews also addressed household roles, rules, and sources of advice, generally using a recent-month anchor. School professionals selected a clearly remembered event they had observed or handled during the preceding year. Follow-up questions covered the source of information, adult actions, decision authority, child voice or refusal, class size, school rules, and home--school handoff. Interviewers adapted these prompts to the participant and event.

Before discussing a conflict, interviewers explained the topic and children\textquotesingle s right to skip questions or stop. The second batch used a neutral or happy-event narration exercise; the first batch used interests, travel, or shared acquaintances. Interviewers helped children recall a disagreement and clarified the people involved, actions, sequence, feelings, and aftermath. They simplified or repeated questions and invited children to correct their summaries. Some sessions used parent reminders or researcher-supplied event cues. Clarification could include asking which of two meanings a child intended.

The family-interview protocol sought paired accounts of the same conflict. If the later-interviewed child or caregiver did not mention it spontaneously, the researcher reminded them of the event described by the other family member and invited their own account. If a corresponding account could not be elicited, another conflict could be discussed. The protocol specified separate parent and child interviews and prohibited viewing or correcting the other\textquotesingle s account. The sisters\textquotesingle{} session began jointly before the interviewer requested separate accounts. Implementation summaries document caregiver help with understanding, recall, or answering in five child sessions: four in the first batch and one in the second batch. One further session had a technical interruption. In the second batch, interviewers asked caregivers to withdraw; when one caregiver supplied answers, the interviewer redirected questions to the child and waited for the child\textquotesingle s response. These records distinguish assistance from physical presence (Table S17). Authors translated quotations and checked them against transcripts, retaining prompt and speaker context where needed.

Participation required guardian permission and child assent; interviewers described the rights to skip, correct, rest, or stop and the exception to confidentiality for current serious danger. Implementation summaries distinguish interviewer confirmations from recorded examples. We used \textbf{everyday fairness} as an analytic lens, retaining participants\textquotesingle{} expressions during open coding before applying the six issues. Table S17 summarizes procedural details and reporting limits across interview batches.

\subsection{Study 2: event-centered analysis}\label{study-2-event-centered-analysis}

An event had a distinct trigger, identifiable participants, at least one observable action, and enough aftermath to distinguish it from another story. We created one source-linked primary-story record for each of the 74 interviews. Seventy met event-analysis criteria: 22 child, 26 caregiver, and 22 teacher accounts. Four lacked sufficient event structure. Event correspondence was checked across transcripts from all 11 families with separate child and caregiver records, matching people, setting, timing, trigger, and key actions. Machine assistance supported locating and comparing source passages. Seven pairs described the same focal event: six child--mother pairs and one child--adult-sister caregiver pair. Three families did not yield alignable focal accounts; one child account did not meet event eligibility. The 70 analyzable primary accounts therefore represent 63 unique primary events.

\begin{figure*}[t]
\centering
\includegraphics[width=\linewidth]{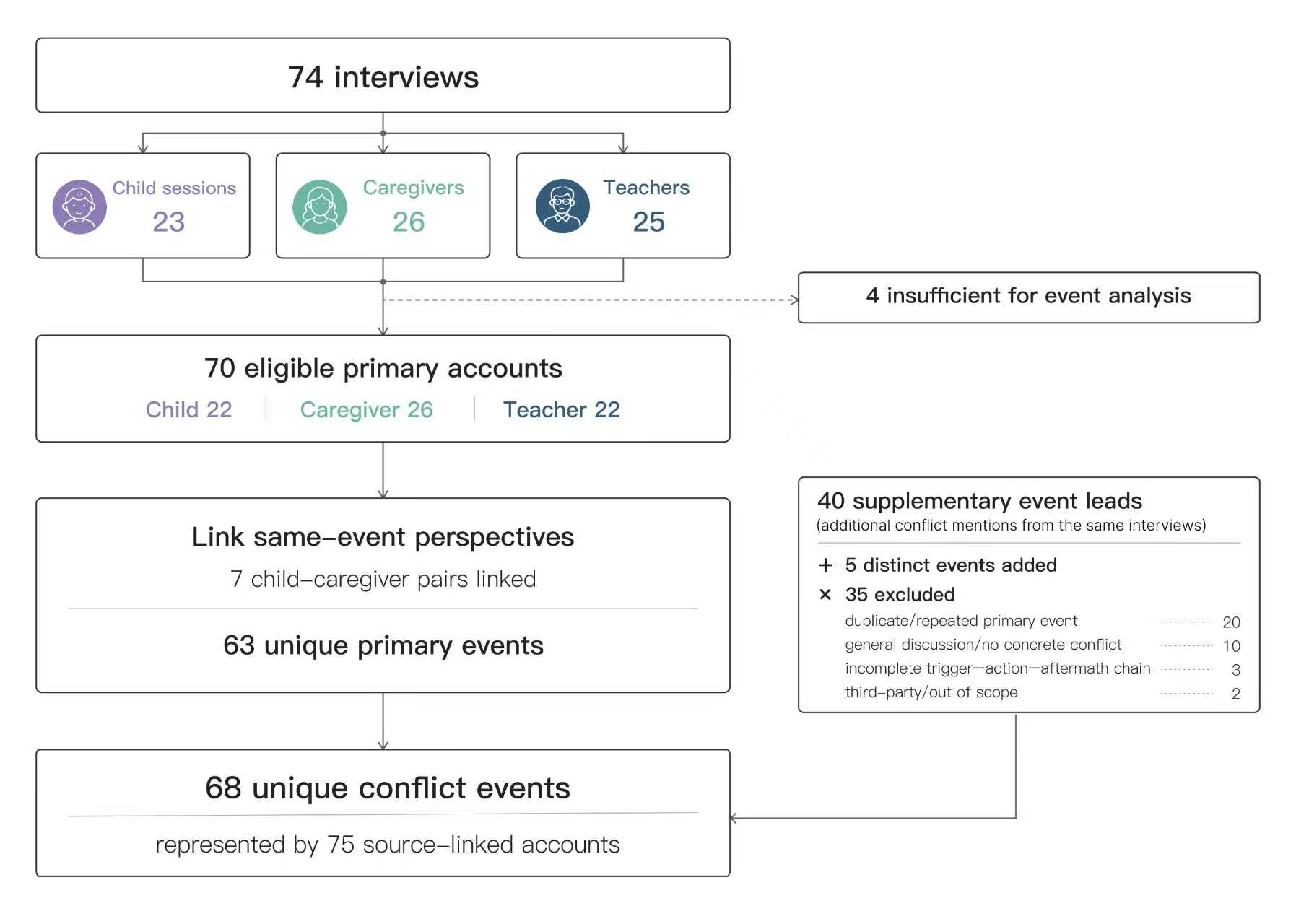}
\caption{Construction of 68 unique conflict events from 74 interviews and five retained supplementary accounts.}
\Description{Seventy-four interviews yield 70 eligible primary accounts. Seven child--caregiver same-event links give 63 unique primary events; five distinct supplementary events bring the corpus to 68 events and 75 source-linked accounts. The seven links comprise six child--mother pairs and one child--adult-sister caregiver pair.}
\label{fig:3}
\end{figure*}

Independent review retained five of 40 supplementary story leads as complete, distinct events: two from child-session records and three from caregiver-session records. The 35 excluded leads comprised 20 repeated primary events or excerpts, ten general discussions without a concrete conflict, three incomplete trigger--action--aftermath chains, and two third-party or out-of-scope accounts. Checking the five retained leads against all linked primary events found no further duplicates. The corpus contains 75 source-linked event accounts representing 68 unique events (Table S11; Fig.~\ref{fig:3}). Source-record roles identify the indexed interview, not every speaker within it. The two sisters in one child session and incidental child contributions within a caregiver session remain within their respective source records.

Analysis began with an open pass comparing reported sequence, participant interpretation, adult action, relational consequences, and counterexamples without the six issue names. We reconstructed conflict trajectories from participants\textquotesingle{} recollections across six aspects: initial dispute, child\textquotesingle s prior response, first adult response, later coordination, record or institutional continuation, and final change or unresolved issue. We left unmentioned stages uncoded and recorded the absence of later coordination when participants described an event ending locally. A deductive pass then applied the six Study 1 issues as multi-label judgments, each tied to a narrative pointer. An open residual field retained clear issues outside the six; insufficient information was recorded separately.

Role coding separated observable actions, care duties, support needs, and proposed actions. For each proposed action, we retained its proposer, temporary and final deciders, evidence basis, objection or correction route, and review time. Study 1\textquotesingle s ``primary change target'' describes whom an intervention directly tries to change; Study 2\textquotesingle s ``support need'' describes who or what needs support in an event.

Every evaluative segment was labeled as a child\textquotesingle s direct words, observable child behavior, adult inference, or adult normative judgment. Same-event comparisons retained each participant\textquotesingle s account, including agreements, differences, and prompted recall; none involved a school-professional counterpart. Independent claim checks used source-blinded, equal-information summaries for selected mechanism examples. Event correspondence was assessed across all dual-source families. Unmentioned information remained ``not mentioned.'' Main-text cases were selected for completeness, role and relationship coverage, trajectory clarity, boundary value, and negative-case value. They explain mechanisms rather than frequency. We also compared each primary account with a behavior-and-immediate-handling summary (Table S11b).

We coded knowledge-to-action transfer when a participant named an external source and described its use in a real conflict. The independent claim audit assessed four selected paired mechanism examples and one boundary case; the complete set comprises seven same-event pairs (Tables S12 and S16).

\subsection{Cross-study synthesis}\label{cross-study-synthesis}

For each RQ, we connected a Study 1 pattern to a Study 2 mechanism or counterexample and recorded the resulting design inference (\ref{app:fairness-traceability}). Both studies had to contribute to that inference. Legal and institutional premises remained separate, as did literature-level change targets and event-level support needs.

\subsection{Traceability, quality, and ethics}\label{traceability-quality-and-ethics}

Study 1 assigns each report a stable \texttt{L-} identifier linked to the evidence ledger; literature evidence carries both reference numbers and \texttt{L-} identifiers. Study 2 uses deidentified participant identifiers with prefixes \texttt{C} for child, \texttt{P} for caregiver, and \texttt{T} for teacher or school professional, followed by an event number (e.g., \texttt{-E01}). Identifiers follow a study-wide sequence spanning data types. Public indices contain only bibliographic data and deidentified summaries; internal indices separately hold page, transcript-turn, or timestamp pointers.

Interviewers were trained in child assent, privacy, distress, and serious-disclosure procedures. The procedures were reviewed by the institutional ethics committee and a panel of child-psychology specialists. Child-psychology specialists remained available online as backup during fieldwork, providing timely consultation if interviewers encountered concerns. The response plan was to stop routine questioning, check immediate safety, and contact the project lead and specialist backup while recording minimal information. In C-18, with the mother outside the room at the interviewer\textquotesingle s request, the child first described fear of maternal anger. The interviewer clarified whether this meant concern for the mother\textquotesingle s unhappiness or fear of being scolded; the child identified scolding. The interview then returned to peer topics. No interview in the study raised an indication of harm that required the response plan. Recordings, transcripts, and contact information were handled separately under the disclosed data-management plan. The ethics approval permitted AI-assisted processing of deidentified interview material. We deidentified inputs before machine-assisted source location and comparison and stored original interview responses separately from AI outputs. Public excerpts were deidentified, and retention followed the consent-defined limits.

Tables S10 and S14 report each quality-check sample, reviewer overlap, pre-adjudication agreement, and coverage boundary.

\section{Study 1 Results: What Prior Research Explains and Intervenes On}\label{study-1-results-what-prior-research-explains-and-intervenes-on}

Study 1 uses 221 peer-reviewed reports linked to 213 study or project families. The fairness analysis includes 91 reports, the adult-response or educational-support analysis includes 162, and the direct-conflict technology analysis includes 25. These views overlap, so each result retains its own denominator. The 55-report framework-development and evaluation-source subset sits within the 91 fairness reports; the 70 structured-support reports sit within the 162 support reports. The 25 technology reports form an overlapping functional view.

The reports span 1970--2026: 53 appeared before 2000, 44 in 2000--2009, 67 in 2010--2019, and 57 in 2020--2026. They include observational and interview research on conflict, educational and adult-support evaluations, and technology design and assessment reports. Table S3d summarizes the corpus; the accompanying report registry identifies every publication and its analysis-view membership.

\subsection{The literature supports an initial six-issue fairness framework}\label{the-literature-supports-an-initial-six-issue-fairness-framework}

\subsubsection{Six recurring issues specify what remains disputed}\label{six-recurring-issues-specify-what-remains-disputed}

\begin{figure*}[t]
\centering
\includegraphics[width=\linewidth]{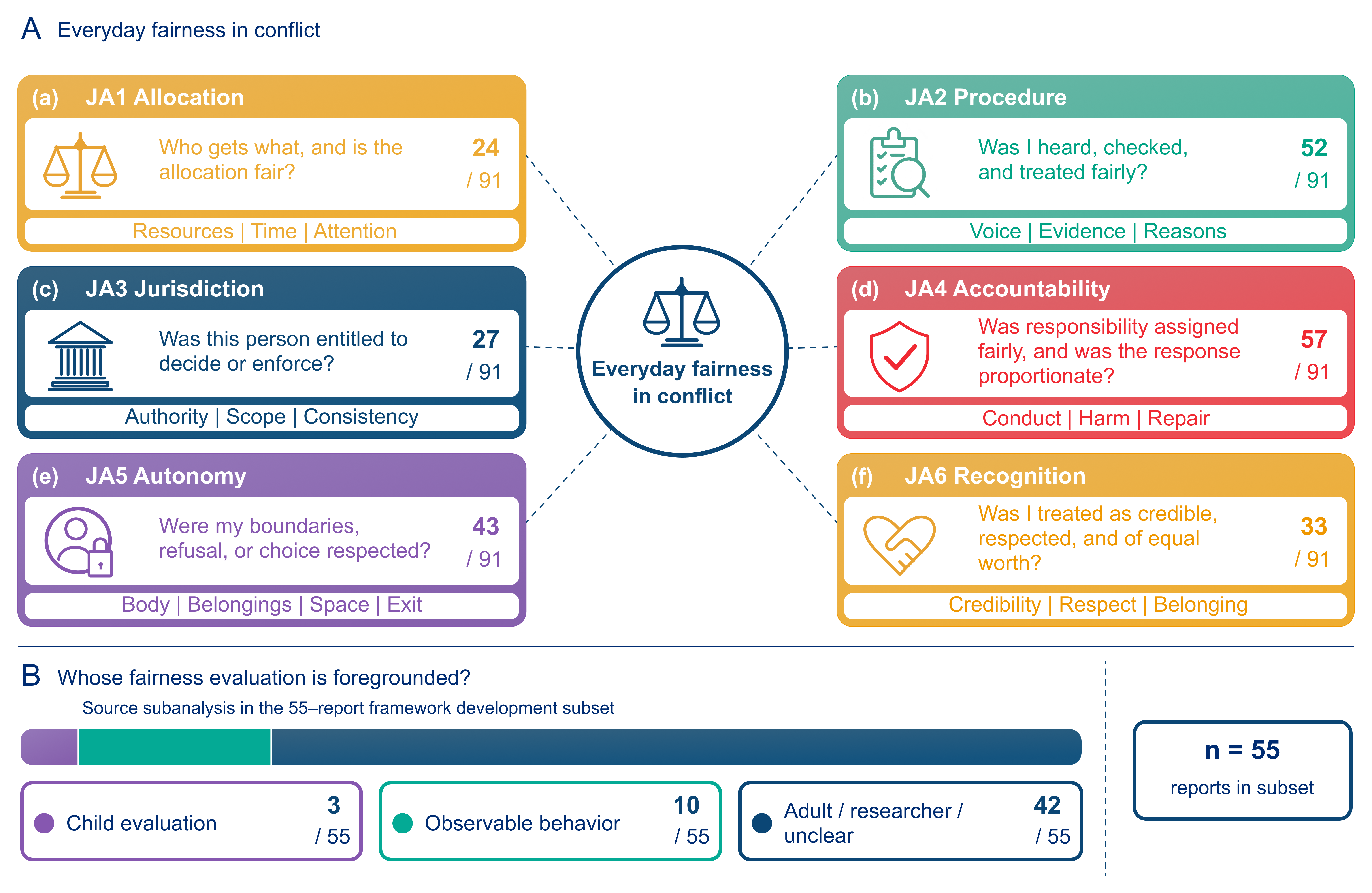}
\caption{Panel A shows six overlapping fairness issues in 91 reports: allocation (JA1), procedure (JA2), jurisdiction (JA3), accountability (JA4), autonomy (JA5), and recognition (JA6). Panel B assigns one primary evaluation source to each report in the 55-report framework-development subset.}
\Description{Six overlapping fairness issues from 91 reports: allocation 24, procedure 52, jurisdiction 27, accountability 57, autonomy 43, and recognition 33. A lower bar reports a mutually exclusive source-of-evaluation subanalysis in the 55-report framework development subset: child self-report in 3, observable child behavior in 10, and adult or researcher inference or unclear source in 42.}
\label{fig:4}
\end{figure*}

Procedure and accountability each have more than twice the report-level coverage of allocation (Fig.~\ref{fig:4}). This pattern foregrounds how conflicts are handled alongside what is distributed. The framework distinguishes six overlapping \textbf{fairness issues}. A fairness issue identifies the aspect of fair treatment that remains open to disagreement, explanation, or revision. The issues provide a common event-level language while allowing several to co-occur.

Across the 91 fairness, legitimacy, or responsibility reports, multi-label coding identified allocation in 24 reports, procedure in 52, jurisdiction in 27, accountability in 57, autonomy in 43, and recognition in 33. \citet{ref064}~(\texttt{L-079}), for example, directly asked children to evaluate a mother\textquotesingle s unfair directive in peer conflict and engaged jurisdiction, accountability, and refusal or property boundaries. It contributes to both the fairness and adult-response evidence views. Fig.~\ref{fig:4} presents the framework and its overlapping report-level coverage.

\textbf{Allocation} asks: Who gets what, and is the allocation fair? It covers comparative claims about shared objects, opportunities, time, attention, turns, and outcomes, including whether equality, need, contribution, or prior claim should govern distribution. ``I also want it'' alone is a preference; allocation becomes contestable when participants compare entitlements or allocation principles. Conceptual support includes sibling and peer negotiations over resources and parental attention [\citealp{ref011},~\texttt{L-101}; \citealp{ref057},~\texttt{L-069}].

\citet{ref057} examined ownership alongside children\textquotesingle s autonomy and parental authority in sibling disputes. We distinguish allocation because deciding who is entitled to an object differs from deciding who controls it or may settle the dispute.

\textbf{Procedure} asks: Was I heard, checked, and treated fairly? It covers opportunities to speak, be heard, check an allegation, receive reasons, participate, and request review. Disliking an outcome is insufficient unless the route to that outcome is itself challenged. Studies of dialogue, mediation, and adult response show why voice, fact checking, and explanation matter regardless of who ``wins'' [\citealp{ref070},~\texttt{L-001}; \citealp{ref062},~\texttt{L-078}].

The mother--child discussion study [\citealp{ref070},~\texttt{L-001}] examined mothers\textquotesingle{} reasons alongside conflict resolutions. This separation supports examining the decision process in its own right.

\textbf{Jurisdiction} asks: Was this person entitled to decide or enforce? It concerns the source, scope, consistency, and legitimacy of a rule or of the person interpreting, enforcing, or overriding it. Adult presence does not by itself create a jurisdiction dispute; the dispute arises when authority is claimed, denied, inconsistently exercised, or extended beyond its accepted scope. Cross-cultural and family studies show children reasoning about adult authority and the boundaries of personal choice [\citealp{ref075},~\texttt{L-013}; \citealp{ref064},~\texttt{L-079}].

\citet{ref064} asked children to evaluate a mother\textquotesingle s directives in different conflict situations. We distinguish jurisdiction because a person\textquotesingle s entitlement to direct an action can be questioned separately from the process used to hear the dispute.

\textbf{Accountability} asks: Was responsibility assigned fairly, and was the response proportionate? It covers who acted, intention and foreseeability, resulting harm, mitigating conditions, sanction, apology, restitution, and whether repair is proportionate and sincere. A reported punishment or apology is insufficient unless responsibility, proportionality, or authenticity is at issue. Research on sibling conflict and apology illustrates how children and adults coordinate intention, harm, blame, and repair [\citealp{ref055},~\texttt{L-091}; \citealp{ref065},~\texttt{L-073}].

\citet{ref055} examined caregivers\textquotesingle{} responsibility judgments and their discussions with children about conflict. We distinguish accountability because the action alone does not explain how responsibility was assigned or to whom an explanation or repair is owed.

\textbf{Autonomy} asks: Were my boundaries, refusal, or choice respected? It covers control over one\textquotesingle s body, possessions, space, privacy, participation, refusal, and exit. General independence or personal preference is insufficient unless another participant or authority crosses, denies, or compels a boundary. Conceptual support includes conflicts over possession, personal choice, unwanted contact, and adults\textquotesingle{} power to settle children\textquotesingle s disputes [\citealp{ref057},~\texttt{L-069}; \citealp{ref064},~\texttt{L-079}].

\citet{ref064} also asked about disobeying a mother\textquotesingle s unfair directive. This makes refusal available for analysis alongside judgments of conduct and authority; we distinguish autonomy where the dispute concerns the child\textquotesingle s control or boundary.

\textbf{Recognition} asks: Was I treated as credible, respected, and of equal worth? It covers credibility, stigma, exclusion, equal regard, belonging, and whether a participant is treated as a legitimate member of the relationship. General distress or low relationship quality is insufficient unless disbelief, disrespect, exclusion, or damaged standing is part of the complaint. Studies of exclusion, bullying, and family conflict show that being treated as ``the troublesome child,'' an outsider, or a less-valued sibling can be the issue itself [\citealp{ref013},~\texttt{L-016}; \citealp{ref055},~\texttt{L-091}].

The study of unfair teacher treatment [\citealp{ref013},~\texttt{L-016}] reported suspicion and humiliation in students\textquotesingle{} accounts. We distinguish recognition because damaged credibility or standing can remain a concern after the procedure for checking a claim has ended.

We synthesize six distinctions that prior studies treat separately. Table S4a gives source locations and inferential limits.

Several fairness issues can occur within one event. Table~\ref{tab:fairness-definitions} provides definitions, inclusion boundaries, counterexamples, handling modes, and conceptual sources.

\subsubsection{The literature rarely foregrounds children\textquotesingle s own fairness evaluations}\label{the-literature-rarely-foregrounds-childrens-own-fairness-evaluations}

Within the 55-report framework development subset, the mutually exclusive basis of evaluation was child self-report or evaluation in three reports, observable child behavior in ten, and adult or researcher inference or unclear source in 42. We did not retrospectively impute evaluation source for the remaining 36 fairness reports. This bounded subanalysis motivated separate child, caregiver, and teacher accounts in Study 2 because adult interpretation could not stand in for children\textquotesingle s experience.

\subsubsection{Boundary checks position the six issues as analytic lenses}\label{boundary-checks-position-the-six-issues-as-analytic-lenses}

Three trained reviewers applied the six distinctions to 60 difficult literature excerpts, with two independent judgments per excerpt. Initial agreement was 85.0\% (Gwet\textquotesingle s AC1=.744; Fleiss\textquotesingle{} kappa=.637). Procedure and jurisdiction produced the weakest boundaries. Reviewers found no evidence that required a seventh issue in the open residual search. This audit measures repeatable application. Table~\ref{tab:fairness-definitions} and Table S10 provide definitions, counterexamples, issue-level results, and the resolution record.

The \textbf{six-issue fairness framework} is unranked and multi-label. Its unit is the disputed meaning within an event, not a child trait or exclusive conflict type. Relationship, emotion, observable action, strategy, and outcome remain separate descriptors. The framework identifies what participants contest before a system or adult selects support, verification, or action.

\subsection{Structured-intervention reports emphasize competence over natural conflict}\label{structured-intervention-reports-emphasize-competence-over-natural-conflict}

\begin{figure*}[t]
\centering
\includegraphics[width=\linewidth]{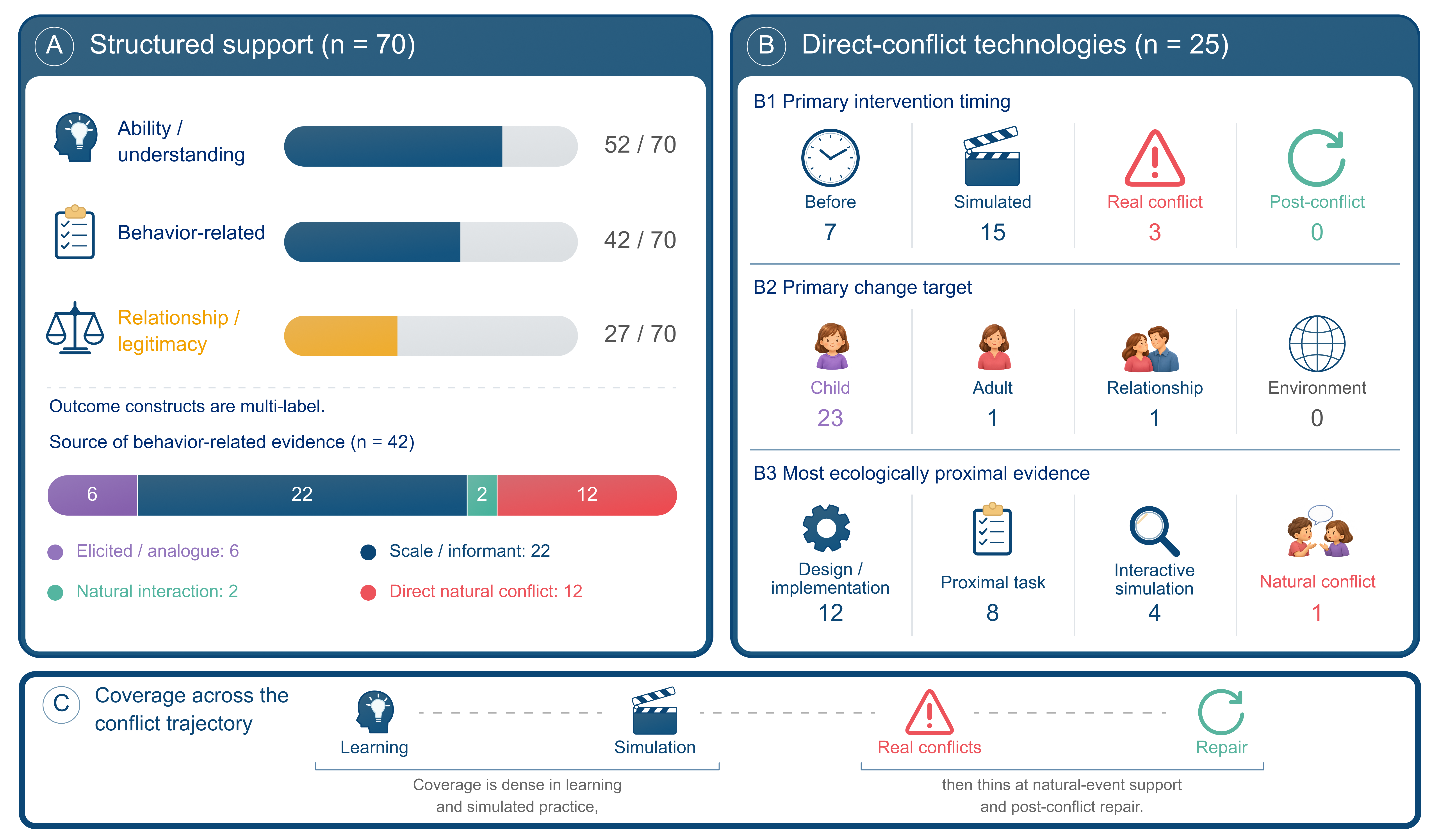}
\caption{Panel A shows overlapping outcomes in 70 structured-support reports and one primary evidence source for each of 42 behavior-related reports. Panel B codes 25 direct-conflict technologies by primary timing (B1), change target (B2), and most ecologically proximal evidence, including design-only reports (B3). Zero post-conflict reports means none primarily targets that timing. Panel C qualitatively synthesizes Panels A and B: coverage is dense in learning and simulation and thin in natural-conflict support and post-conflict repair. Panels retain their own denominators.}
\Description{Three evidence-coverage panels. Among 70 structured-support reports, overlapping outcomes include ability or understanding in 52, behavior-related outcomes in 42, and relationship or legitimacy outcomes in 27; 12 of the 42 behavior-related reports directly observe or event-record natural conflict. Among 25 direct-conflict technology reports, primary timing is 7 before conflict, 15 simulated, 3 during real conflict, and 0 primarily after conflict; primary change targets are 23 children, 1 adult, 1 relationship, and 0 environments; one report reaches natural-conflict behavior as its most ecologically proximal outcome. Panel C presents a qualitative synthesis of coverage across Panels A and B.}
\label{fig:5}
\end{figure*}

Support research mostly measures learning or reported behavior: only 12 of 42 behavior-related reports directly observe or record natural conflict (Fig.~\ref{fig:5}A).

\subsubsection{Structured studies mainly measure learning and reported behavior}\label{structured-studies-mainly-measure-learning-and-reported-behavior}

The structured-support literature concentrates on whether children learn conflict-related knowledge or strategies. Within the 162 support and intervention reports, 70 describe a structured conflict-education, SEL, family-delivered, assessment, or design program. Full-text review showed that 69 reached at least one substantive outcome construct and one measured design or feasibility only. Multi-label coding identified 52 ability/understanding reports, 42 behavior-related reports, and 27 relational-quality, conflict-pattern, or legitimacy reports. A report may span more than one construct, so these totals cannot be summed. Fig.~\ref{fig:5} maps measurement coverage, not intervention success.

Twelve of the 42 behavior reports directly observe or event-record a naturally occurring conflict. Six observe responses in elicited or analogue tasks, 22 rely mainly on scales or informant reports, and two observe natural interaction without following an identifiable conflict. Conflict education reaches beyond knowledge, although most behavioral evidence comes from indirect measures or arranged situations. The supplement provides a report-level registry, evidence-source coding where retained, and page-level evidence pointers for audited anchor cases.

\subsubsection{Natural settings reveal the conditions under which skills are usable}\label{natural-settings-reveal-the-conditions-under-which-skills-are-usable}

Structured programs enter through three main change pathways. Classroom curricula teach emotion recognition, perspective taking, negotiation, and peer mediation. Family programs change caregiver emotion, discipline, and sibling mediation. Relationship-oriented programs make shared practice and family discussion the direct intervention target. Child competence, adult action, and relationship process can all be intervention entry points [\citealp{ref062},~\texttt{L-078}; \citealp{ref019},~\texttt{L-009}; \citealp{ref041},~\texttt{L-088}]. Parent beliefs and mediation training also alter when adults intervene and what negotiation space children receive [\citealp{ref052},~\texttt{L-082}; \citealp{ref049},~\texttt{L-110}]. Table S5 reports outcome coverage and the most-direct evidence-source audit for the structured-support reports.

Naturalistic family and interaction studies distinguish possessing a strategy from using it in context. Peer responses, adult entry, sibling relationship quality, and setting rules affect use. Studies of natural behavior must examine both individual competence and the conditions that let children use it [\citealp{ref073},~\texttt{L-071}; \citealp{ref067},~\texttt{L-068}; Table S5b]. Ability/understanding, behavior-related outcomes, and relational/legitimacy consequences answer different questions; ecological proximity, maintenance, and transfer scope qualify the evidential reach of each.

Two independent reviewers examined ten boundary examples. They supported nine classifications and rejected one that treated a self-reported strategy questionnaire as situated performance. The rule counted task performance only when a study observed an actual response or action in a defined situation (Table S10).

\subsection{Current direct-conflict technologies mainly support children\textquotesingle s skill learning and practice}\label{current-direct-conflict-technologies-mainly-support-childrens-skill-learning-and-practice}

Technology concentrates on preparation and simulation: in 22 of 25 reports, support primarily precedes or simulates conflict, and none primarily targets post-conflict work (Table~\ref{tab:technology-reports}, Table S6). The three evidence views also have different roles: fairness reports supply disputed meanings, support reports describe interventions and outcomes, and technology reports describe interactive functions.

\begin{table*}[t]
\small
\caption{The 25 direct-conflict technology reports. Short titles identify the systems and research tasks; stable literature identifiers link to the full corpus registry.}
\label{tab:technology-reports}
\Description{Twenty-five direct-conflict technology reports are listed by stable literature identifier, publication year, shortened title, and reference. The identifiers link the reports to the full corpus registry.}
\begin{tabular}{@{}>{\raggedright\arraybackslash}p{0.12\linewidth}>{\raggedright\arraybackslash}p{0.08\linewidth}>{\raggedright\arraybackslash}p{0.72\linewidth}@{}}
\toprule\noalign{}
Report & Year & System or shortened report title \\
\midrule\noalign{}

L-018 & 2019 & Mom, I See You Angry at Me! \citep{ref077} \\
L-026 & 2003 & An Elementary School Violence Prevention Program \citep{tech_026} \\
L-032 & 2025 & Presence and Empathy as Mediators Between Immersion and Prosocial Intentions \citep{tech_032} \\
L-033 & 2023 & Assessment of Boys' Responses to Interpersonal Conflict in Virtual Reality \citep{tech_033} \\
L-040 & 2012 & Applying Evolutionary Psychology to a Serious Game About Children's Interpersonal Conflict \citep{ref030} \\
L-051 & 2026 & Children's Responses to Peer Conflict Scenarios: An Interactive Virtual Reality Assessment \citep{tech_051} \\
L-052 & 2011 & A Computational Approach Towards Conflict Resolution for Serious Games \citep{tech_052} \\
L-054 & 2012 & Virtual Agents in Conflict \citep{ref012} \\
L-055 & 2021 & Wearable E-Textile as a Narrative Mediator for Enhancing Empathy \citep{tech_055} \\
L-056 & 2025 & Whispers of Hope \citep{tech_056} \\
L-057 & 2026 & Social Robots Against Bullying \citep{tech_057} \\

L-059 & 2023 & A Mobile Game for Social Inclusion in Multicultural School Contexts \citep{tech_059} \\
L-061 & 2019 & RegnaTales: Pilot Quantitative Study \citep{ref050} \\
L-062 & 2020 & A Virtual Environment on Moral, Social, and Emotional Learning \citep{tech_062} \\
L-063 & 2015 & Japanese and U.S. Children's Performance on Zoo U \citep{tech_063} \\
L-092 & 2018 & A Robot Mediator for Young Children's Interpersonal Conflict Resolution \citep{ref060} \\
L-093 & 2012 & A Serious Game for Teaching Conflict Resolution to Children \citep{tech_093} \\
L-094 & 2024 & Embo \citep{ref053} \\
L-095 & 2025 & Socially Assistive Peer Mediation Robots for Elementary School Students \citep{tech_095} \\
L-096 & 2012 & Cool School: Where Peace Rules \citep{ref079} \\
L-098 & 2016 & Understanding Player Perceptions of RegnaTales \citep{tech_098} \\
L-100 & 2013 & Participatory Evaluation of an Educational Game for Social Skills Acquisition \citep{tech_100} \\
L-116 & 2026 & Co-Designing VR to Support Empathy and Social Decision-Making \citep{ref036} \\
L-117 & 2013 & My Dream Theatre \citep{tech_117} \\
L-204 & 2023 & Shimpai Muyou \citep{ref082} \\
\bottomrule
\end{tabular}
\end{table*}

\subsubsection{Most systems prepare or simulate conflict and target children\textquotesingle s skills or behavior}\label{most-systems-prepare-or-simulate-conflict-and-target-childrens-skills-or-behavior}

Among the 25 \textbf{direct-conflict technology} reports, 12 are design or prototype studies, nine are empirical interventions, and four are interactive assessments. These labels describe research roles, not levels of evidence. Seven reports primarily intervene before conflict, 15 use simulated conflict, and three enter real conflict. None makes post-conflict work its primary timing. The primary change target is the child in 23 reports, an adult in one, and a relationship in one. No report primarily targets a teacher, classroom, or institutional environment. One report reaches natural-conflict behavior as its most ecologically proximal outcome.

Virtual agents display goal conflict and emotional escalation, while games and mobile applications let children repeat choices. Robots and virtual reality support social decisions and mediation [\citealp{ref012},~\texttt{L-054}; \citealp{ref030},~\texttt{L-040}; \citealp{ref050},~\texttt{L-061}; \citealp{ref036},~\texttt{L-116}]. Despite different media, the corpus concentrates on children\textquotesingle s skill learning and practice, simulated situations, and proximal outcomes (Table S6).

Panel B3 distinguishes design/implementation without an evaluated outcome (12), proximal tasks measuring skills or understanding (8), interactive simulated-conflict behavior (4), and observed natural-conflict behavior (1).

\subsubsection{Technology reports rarely describe how an event record can be checked or corrected}\label{technology-reports-rarely-describe-how-an-event-record-can-be-checked-or-corrected}

Direct-conflict technology reports seldom describe the event infrastructure needed for later review. Across all 25 reports, source traceability and observation--inference separation appeared in two reports each. \citet{ref077}~(\texttt{L-018}) proposed both functions in a mobile concept for parent--child conflict but did not implement them. \emph{Shimpai Muyou} implemented timestamped input logs, separated children\textquotesingle s explicit choices from inferred learner states, and used confidence thresholds to steer later game interaction [\citealp{ref082},~\texttt{L-204}]. One report distinguished system advice from human decision authority. \citet{ref060}~(\texttt{L-092}) implemented a robot that prompted children during a real object-possession conflict while leaving the resolution choice to them. No report described a child channel to add or challenge an event representation, event revision history, or constraints on event access and propagation.

The two human reviewers agreed on 97.1\% of the 175 report-by-function judgments (Gwet\textquotesingle s AC1=.971; Table S10). Section 3.2.3 describes the review sample; Table S6b gives the current 25-report matrix. Existing systems offer interactive practice while seldom reporting how an event record can preserve the issue under dispute.

\section{Study 2 Findings: Reported Fairness Issues in Conflict and Its Handling}\label{study-2-findings-reported-fairness-issues-in-conflict-and-its-handling}

\begin{figure*}[t]
\centering
\includegraphics[width=\linewidth]{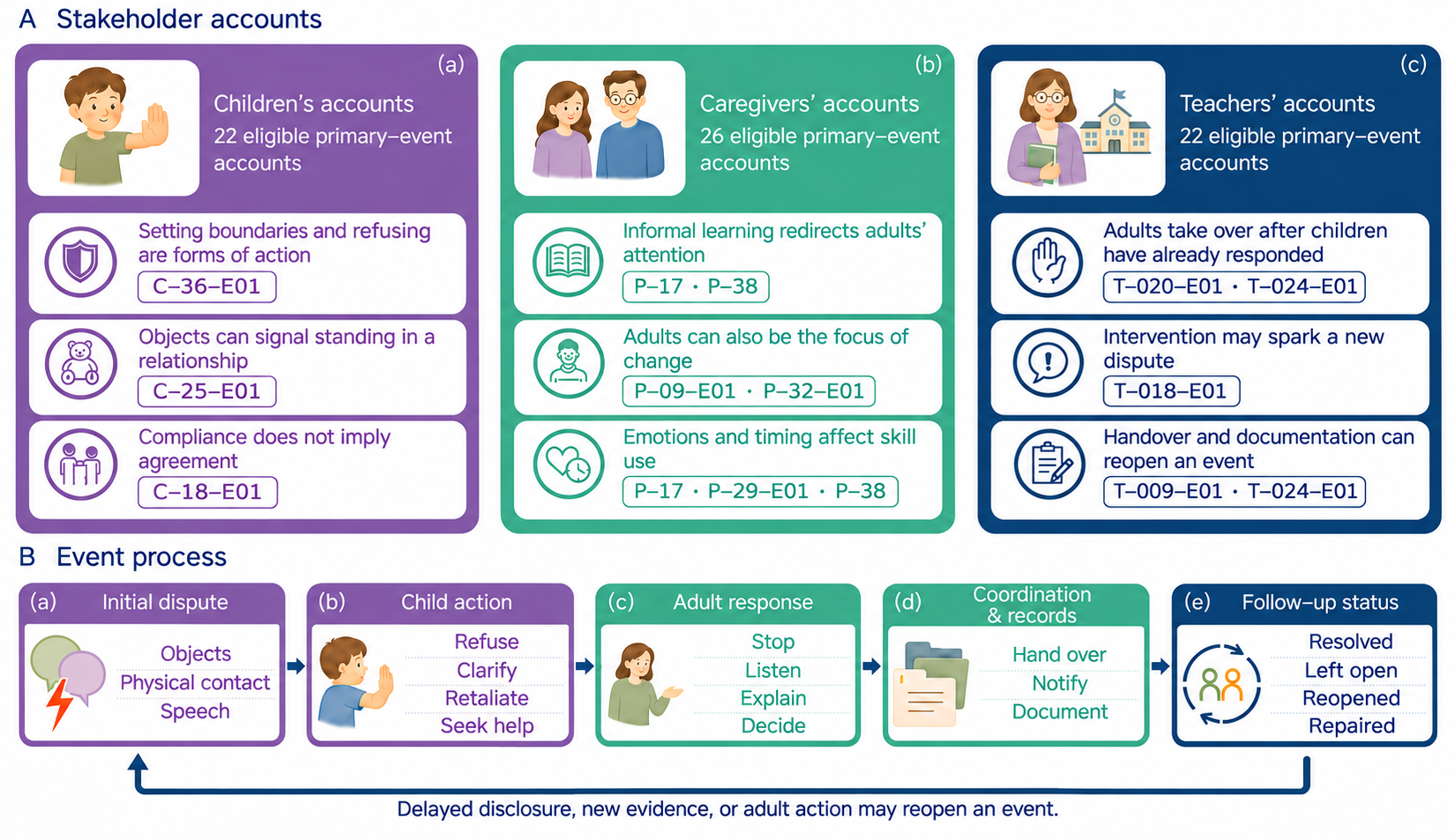}
\caption{Child, caregiver, and teacher accounts reveal complementary concerns across a trajectory that can move, close, or reopen.}
\Description{Three stakeholder panels contribute complementary evidence to a five-state analytic trajectory. The figure does not claim that every participant group reported every stage.}
\label{fig:6}
\end{figure*}

The accounts illustrate several ways fairness can become an issue during conflict and its handling. The following sections organize child, caregiver, and teacher accounts separately because their interview foci differed. Fig.~\ref{fig:6} brings their contributions together as a retrospective analytic trajectory.

The corpus contains 75 source-linked accounts of 68 events (Section~\ref{study-2-event-centered-analysis}, Fig.~\ref{fig:3}). The cases illustrate reported stages, situated perspectives, and changes in the issue under dispute.

\subsection{Children described fairness as lived claims to boundaries, voice, and relationship standing}\label{children-described-fairness-as-lived-claims-to-boundaries-voice-and-relationship-standing}

Across the 22 analyzable child accounts, children framed conflicts as claims about how others treated them: their boundaries, their voice, and their standing in a relationship. They described friends pressing them into unwanted activities, adults joining a children\textquotesingle s game on one side, allocations that signaled lower relationship standing, and responses that ignored intent.

\subsubsection{Refusal and self-resolution were forms of agency}\label{refusal-and-self-resolution-were-forms-of-agency}

C-36-E01 illustrates refusal and self-resolution. The child described being persuaded to go outside in hot weather, struggling to keep up on a scooter, and returning home after the friend rode ahead:

\begin{quote}
``I wish she would not force me. If I don\textquotesingle t want to go out, I should be able not to go.'' (C-36)
\end{quote}

The same child wanted room to act without automatic adult intervention: ``If I can handle it myself, I should solve it myself'' (C-36). The child claimed both protection from coercion and space to resolve a manageable disagreement.

\subsubsection{Objects and rules carried relational meaning}\label{objects-and-rules-carried-relational-meaning}

In C-25-E01, an object dispute became a judgment about relationship standing. Two sisters disputed which handmade book one would give the other after the better books had been reserved for classmates:

\begin{quote}
``I am her own sister, but I am not even as important as her classmate. In front of her classmate, I felt like an ant.'' (C-25)
\end{quote}

For this child, the comparison made through the book carried the injury; its thickness did not explain the complaint. Another child objected when two adults helped an opponent during a card game: ``Adults should not join in. Usually it is just the two of us'' (C-20). The first case connects allocation to recognition, while the second connects a game rule to jurisdiction.

\subsubsection{Compliance coexisted with unresolved agreement}\label{compliance-coexisted-with-unresolved-agreement}

In C-18-E01, a child described starting homework after a second reminder because they feared being scolded if their mother became angry. The interviewer clarified the meaning of this fear during the session (Section~\ref{traceability-quality-and-ethics}). A teacher also distinguished obedience from agreement while reflecting on a required hug:

\begin{quote}
``At their age, in that moment, they probably just obeyed the teacher\textquotesingle s ... instruction. If I told them to stand on the small bench, they stood.'' (T-018)
\end{quote}

These accounts show why visible compliance alone tells an adult little about the child's agreement or consent.

\subsection{Caregivers treated conflict support as situated learning and adult self-change}\label{caregivers-treated-conflict-support-as-situated-learning-and-adult-self-change}

Caregivers described difficulty using advice during conflict even when they knew the principle, and some identified their own behavior as needing change. Across the 26 caregiver accounts, participants drew on books, teachers, relatives, peers, short videos, social media, and their own post-event reflection. They selected, adapted, rejected, forgot, or recovered advice while dealing with emotion, time pressure, public settings, siblings, and inconsistent household rules.

\subsubsection{Informal learning changed what caregivers noticed}\label{informal-learning-changed-what-caregivers-noticed}

P-38 learned from a neighbor and parenting media to attend to a child\textquotesingle s emotion before demanding a complete explanation. The advice changed how the caregiver interpreted their own habitual questioning:

\begin{quote}
``I realized that the disadvantage they described was exactly what I often do. I am impatient: I want to understand the event and solve it first, and only then deal with emotion.'' (P-38)
\end{quote}

P-17 said psychology and parenting books helped reframe apparent defiance as compressed emotion that a young child could not yet separate or articulate. Such sources gave caregivers more ways to respond. Participants still judged the advice against the specific child and setting.

\subsubsection{The adult could be part of the change target}\label{the-adult-could-be-part-of-the-change-target}

Caregivers also placed their own conduct inside the problem. In a small exchange about reciprocal help, P-09 accepted the child\textquotesingle s objection and explained: ``I cannot use my identity as his mother to suppress him. I don\textquotesingle t think that would be right'' (P-09). The family later created a shared monitoring practice in which child and parent could mark each other\textquotesingle s behavior. P-32 made adult accountability still more explicit:

\begin{quote}
``When I do something wrong, I also have to apologize to him.'' (P-32-E01)
\end{quote}

These caregivers treated adult conduct as part of the intervention target. Conflict support may need to address adult emotion regulation, reciprocal explanation, apology, or the surrounding rule.

\subsubsection{Knowing a principle did not guarantee access to it during conflict}\label{knowing-a-principle-did-not-guarantee-access-to-it-during-conflict}

Participants distinguished reflective knowledge from live use. P-17 described nightly conversations in which a child could generate many alternatives to anger, then contrasted that competence with the next everyday incident:

\begin{quote}
``He knows many options, but ... when a conflict actually happens in everyday life, his first reaction is to explode.'' (P-17)
\end{quote}

P-38 reported the same problem on the adult side: ``When emotion takes over, I cannot remember it; I may still lose my temper, and regret it afterward'' (P-38). P-29 said a calming exercise could become irritating when badly timed: ``Sometimes, if I am too angry and take the course, it may make me even more irritated'' (P-29-E01). Caregivers located the difficulty in retrieval and timing. A principle learned outside an event could become inaccessible amid emotion, speed, and other people\textquotesingle s presence. Measures of prior learning do not capture this situated failure of access. Conflict support may need to address adult conduct, household rules, and the interaction itself.

\subsection{Teacher accounts trace fairness issues through multi-stage institutional handling}\label{teacher-accounts-trace-fairness-issues-through-multi-stage-institutional-handling}

The 22 analyzable teacher accounts show how school conflicts can continue beyond the first response through handoff, review, and contact with families. All 25 teacher interviews contributed to thematic and negative-case analysis. Six information-rich events support the detailed mechanism comparison in Table S7. Fig.~\ref{fig:6} places this institutional perspective alongside child and caregiver accounts.

\subsubsection{The first adult inherited a conflict children had already acted upon}\label{the-first-adult-inherited-a-conflict-children-had-already-acted-upon}

Teachers entered conflicts after children had interpreted and acted on them. Children ignored, objected, clarified, retaliated, requested repair, sought help, or stayed silent before an adult entered. In T-020-E01, a child repeatedly denied classmates\textquotesingle{} accusation before throwing a peer\textquotesingle s book; the teacher inherited both a credibility dispute and a retaliatory act. In T-024-E01, a child trapped by peers withheld the event at school and told a caregiver later, carrying the incident across settings. In T-003-E01, a quiet child disclosed more in a private conversation than before classmates. The adult\textquotesingle s point of entry shaped which version became actionable.

\subsubsection{Adult action could resolve one problem and create another}\label{adult-action-could-resolve-one-problem-and-create-another}

In T-018-E01, the teacher\textquotesingle s required hug stopped the quarrel but introduced a bodily-consent issue. In T-020-E01, a substitute teacher requested return and apology, then referred refusal to the homeroom teacher; the visible behavior ended before the accusation and prior label were resolved. T-003 described the pressure to calm a classroom quickly, then reflected on what fuller support would require:

\begin{quote}
``Both children need guidance, emotional de-escalation, and follow-up---not just thinking about settling the matter quickly.'' (T-003)
\end{quote}

Where an event needs a record, adult intervention and any dispute it creates may be relevant to later review.

\subsubsection{Handoffs, delayed disclosure, and records reopened events}\label{handoffs-delayed-disclosure-and-records-reopened-events}

T-024-E01 moved from a duty teacher\textquotesingle s safety response to home disclosure, caregiver contact, homeroom review, school leadership, and communication among several families. Apology letters were retained and shared, while a request for a public confession video was refused. In T-009-E01, a borrowing dispute became a theft allegation, false stamp, and rumor; in T-020-E01, a prior reputation affected credibility. Records and labels linked one interaction to later decisions. Among ten reviewed trajectory examples, seven contained later investigation, handoff, home--school coordination, classroom reflection, or record continuation, while three ended without a second adult or institutional continuation.

\subsection{The six issues accumulated, shifted, and sometimes arose from intervention}\label{the-six-issues-accumulated-shifted-and-sometimes-arose-from-intervention}

\begin{figure*}[t]
\centering
\includegraphics[width=\linewidth]{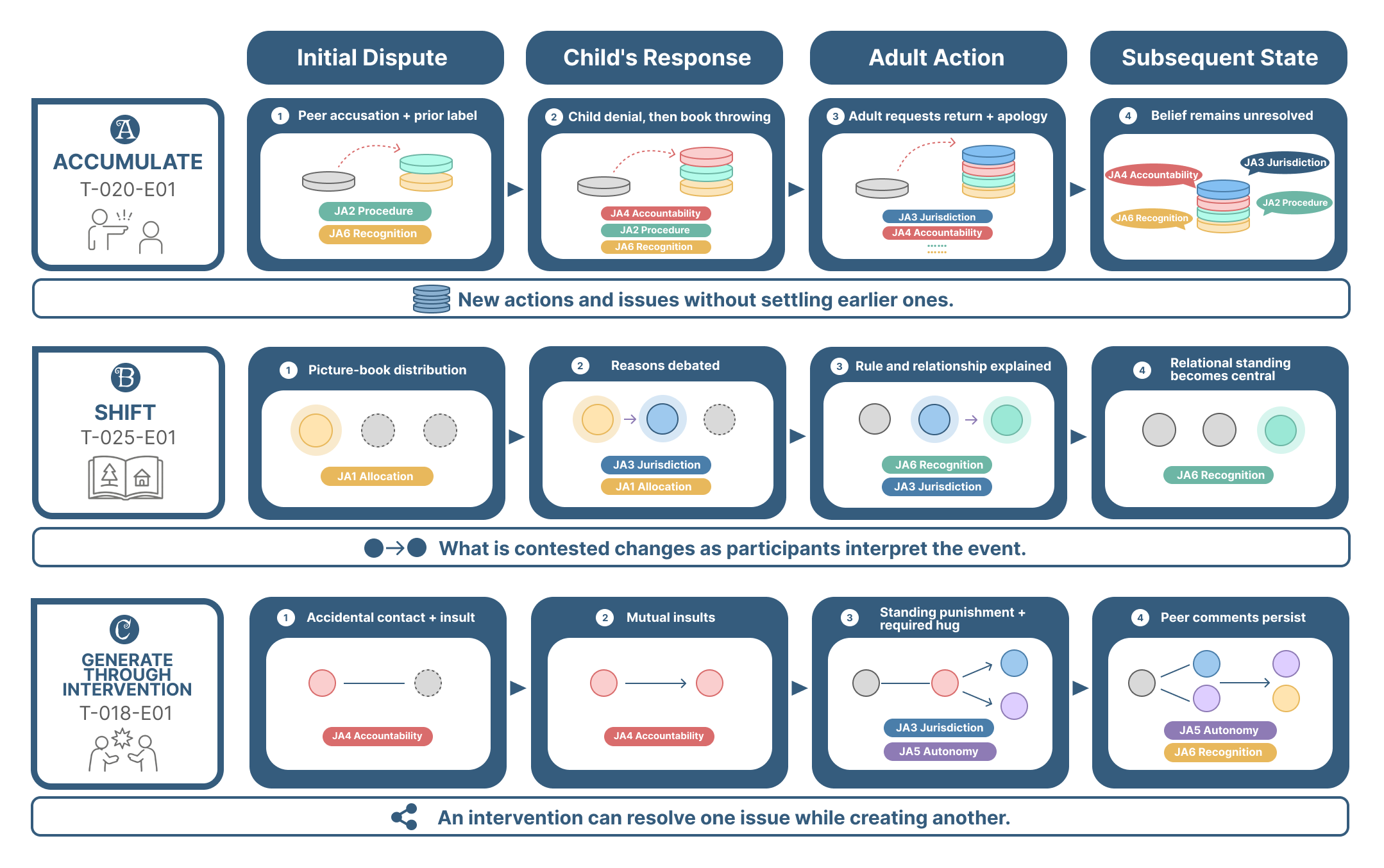}
\caption{Three reported teacher cases illustrate accumulation, shift, and issues arising through adult intervention; issue labels follow Fig.~\ref{fig:4}.}
\Description{Three retrospectively reported trajectories illustrate changes in fairness issues. In accumulation, procedure and recognition gain accountability and jurisdiction as accusation, denial, book throwing, and adult referral unfold. In shift, a picture-book dispute moves from allocation toward jurisdiction and recognition. In generation through adult intervention, a standing punishment and required hug add jurisdiction and autonomy to an accountability dispute.}
\label{fig:7}
\end{figure*}

Adult intervention could introduce a new fairness issue while addressing an existing dispute. Fig.~\ref{fig:7} shows three reported sequences in which issues accumulated, shifted, or arose through intervention.

In T-020-E01, a thrown book after repeated accusations combined accountability for retaliation with procedure for an unverified allegation and recognition concerning a prior reputation. In T-025-E01, a picture-book dispute moved from allocation toward a sharing rule and relationship standing. In T-018-E01, a required hug intended to reconcile children introduced a bodily-autonomy issue and a question about teacher authority. No event required the open residual category; the challenge search of 38 adjacent items and ten full-read candidates identified no coherent seventh issue.

The same event could assign different action positions to different people. In T-022-E01, one child lent a paper toy and the friend drew on it without permission. The owner struck first; the friend struck back hard enough to injure a baby tooth. Children, teachers, and caregivers then occupied different positions in medical care, fact finding, discipline, compensation, and relationship repair. The observable actor, person owed care, person needing support, and authorized decider were different people. T-008-E01 moved fact checking and compensation across school and home. In T-024-E01, several adults divided safety, communication, review, and repair.

Seven linked child--caregiver pairs permit comparison within the same events (Table S16). They include agreement as well as different emphases. In the tablet dispute, both accounts describe the mother\textquotesingle s intervention and reconciliation, while the child foregrounds interrupted play. In the birthday-cake dispute, the mother described initially remaining silent, then supporting the child\textquotesingle s reasoning as the grandmother and father pressed the child. These cases keep disagreement within a relationship separate from a presumed child--adult divide. The framework locates whose concern is at issue and when it enters the reported sequence.

\section{Design Implications: From Skill Coaching to Fairness-Aware Conflict Support}\label{design-implications-from-skill-coaching-to-fairness-aware-conflict-support}

We translate the six-issue fairness framework into three design propositions for educational robots, conversational agents, and other conflict-support systems. Study 1 describes what the reviewed support reports address; Study 2 illustrates conditions a system could encounter in practice. Each Evidence paragraph reports a corpus pattern or a participant-described event. Each Design reasoning paragraph explains how that finding could change a system\textquotesingle s next action. The proposed functions are directions for future implementation and evaluation. Fig.~\ref{fig:8} applies the propositions to the six issues; \ref{app:fairness-traceability} gives the complete traceability.

\subsection{Recognize fairness issues before recommending responses}\label{recognize-fairness-issues-before-recommending-responses}

A coach that recommends an apology before identifying the dispute can address the wrong issue. Systems should first help users state what remains disputed, through questions or summaries.

\textbf{Evidence.} The literature provides six distinguishable objects of dispute. Only two of 25 technology reports describe source traceability, counting implementation and concrete proposals together. T-020-E01 illustrates why attribution matters: the teacher reports an accusation and the child\textquotesingle s denial, but a direct child account is unavailable. A thrown book does not resolve whether that accusation was checked.

\textbf{Design reasoning.} Summarizing T-020-E01 as ``threw a book; returned it and apologized'' would direct attention to the child\textquotesingle s response while skipping whether the accusation was checked. Before recommending a response, an agent could ask whose account supports the allegation and whether the child has had a chance to answer it. Prompts and editable summaries could keep these questions open and distinguish observations from interpretations. Evaluation should test users\textquotesingle{} understanding, correction, and burdens of disclosure.

\subsection{Separate action, responsibility, support, and authority}\label{separate-action-responsibility-support-and-authority}

The person who needs support may differ from the person authorized to decide what happens next. Systems should therefore treat action, responsibility, support, and authority as separate questions. They need to locate who acted, who needs support, who owes care, and who may decide the next consequential action.

\textbf{Evidence.} Twenty-three of 25 technology reports primarily target children\textquotesingle s skills or behavior. One report describes differentiated action authority. In the teacher\textquotesingle s account T-022-E01, medical care, fact finding, discipline, compensation, and relationship repair involve different people and schedules.

\textbf{Design reasoning.} Reducing T-022-E01 to ``who was wrong'' would leave an agent unable to route distinct requests: immediate dental care, checking the sequence of blows, deciding school discipline, and negotiating compensation. These tasks have different responsible people and authority requirements. An agent could ask who may authorize each next action and direct the request accordingly. A caregiver\textquotesingle s request for repair does not itself authorize school discipline. Policy, safeguarding duties, and law determine these permissions. The framework connects the active issue to a task, such as hearing an account, checking authority, or seeking consent.

\subsection{Support changing conflict trajectories}\label{support-changing-conflict-trajectories}

A conflict that seems closed at school can reopen at home, so systems should represent an event as a changing trajectory. A fairness issue can accumulate, shift, close, or reopen as people disclose information, hand an event to another adult, or intervene.

\textbf{Evidence.} Twelve of 42 behavior-related reports observe or record natural conflict. None of the 25 technology reports makes post-conflict work its primary timing. In T-024-E01, the teacher recounts home disclosure, family contact, school review, and requests concerning apology records.

\textbf{Design reasoning.} In T-024-E01, securing safety, hearing the disclosure at home, and reviewing the event at school require different information and decisions. Finishing the first task would not settle the later questions. During handoff, an agent could preserve an unresolved question and the next authorized review point. A minor, resolved disagreement may need no record. Where records are needed, access, correction, expiry, and reopening should follow the consequences and local duties. Evaluation must examine safety, premature closure, unwanted disclosure, and workload as well as whether users can reopen a case.

\begin{figure*}[t]
\centering
\includegraphics[width=\linewidth]{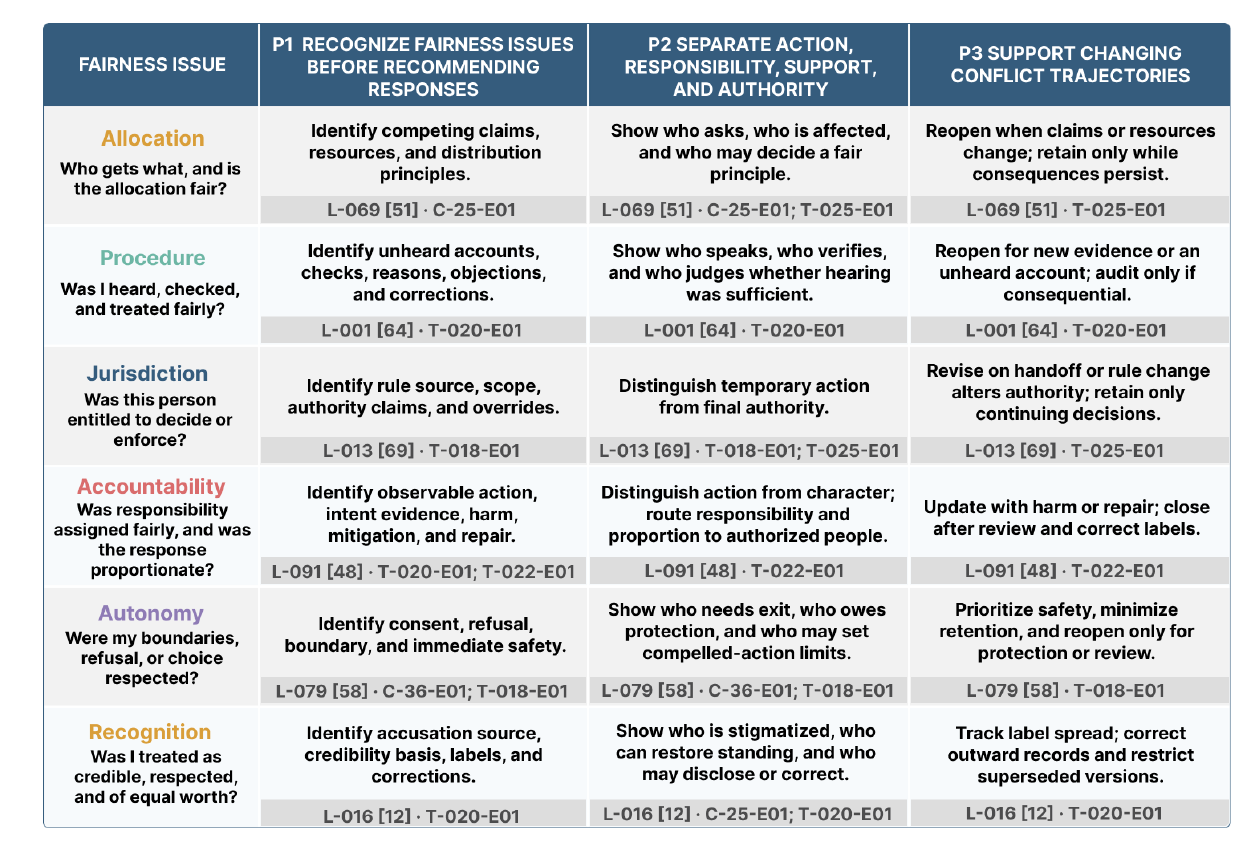}
\caption{The matrix carries each fairness issue through the three design questions introduced in Section 6. Gray chips link each cell to conceptual sources and interview evidence used in the design reasoning; they are not event-code assignments. T-025-E01 informs proposed authority checks and review in the Jurisdiction row; its coded issues are Allocation and Recognition (Appendix A.3).}
\Description{A six-row by three-column matrix. Rows are allocation, procedure, jurisdiction, accountability, autonomy, and recognition. The three design-question columns are recognizing fairness issues before recommending responses, separating action, responsibility, support, and authority, and supporting changing conflict trajectories. Each cell gives a concise design question and evidence anchors from L-identified literature and C-/T-identified interview events.}
\label{fig:8}
\end{figure*}

Fig.~\ref{fig:8} maps the three design questions onto each fairness issue. \ref{app:fairness-traceability} preserves the complete Study 1 and Study 2 evidence mapping and external authority constraints.

\subsection{Example: reframing a conflict-support agent}\label{example-reframing-a-conflict-support-agent}

Consider a proposed agent that a teacher opens after an accusation and a thrown book, drawing on T-020-E01. A strategy coach might recommend an apology. Using the framework, the agent first asks what each person says happened and whether the accusation was checked. It displays the allegation, the reported denial, and missing direct child testimony separately. The teacher can correct the summary; a child can decline to contribute or challenge a description. A procedure concern prompts further listening, accountability prompts proportionate repair, and recognition prompts review of a harmful label. The agent refers disputed facts and disciplinary decisions to an authorized adult. Fig.~\ref{fig:8} traces the proposed actions to the active fairness issues.

In C-25-E01, asking which sister gets which book addresses allocation; asking why classmates receive the better books exposes recognition. Support can address both the allocation principle and the hurt comparison. In T-018-E01, a hug the teacher required ends the quarrel but leaves open whether the child agreed to the contact. Applying autonomy and jurisdiction redirects support toward voluntary repair and review of the teacher\textquotesingle s authority to require contact.

\section{Discussion}\label{discussion}

\subsection{The six-issue fairness framework makes contested treatment visible}\label{the-six-issue-fairness-framework-makes-contested-treatment-visible}

How a conflict is handled is itself a matter of fairness: who is heard, who may decide, and how responsibility and repair are assigned. The \textbf{six-issue fairness framework} answers RQ1 by connecting these questions to what children experience as unfair in a conflict. Organizational-justice research distinguishes distributive, procedural, and interpersonal concerns \citep{ref084}; developmental research distinguishes authority and personal domains \citep{ref063,ref076}; and reviewed conflict technologies mainly target children's skills or behavior \citep{ref030,ref050,ref060}.

Needs theories explain why participation and treatment matter to children. Maslow identifies belonging and esteem \citep{ref092}; self-determination theory identifies autonomy, competence, and relatedness \citep{ref093}. Our framework connects these needs to autonomy and recognition within a conflict: was refusal respected, was the child believed, and was their standing damaged? These distinctions help educators identify unfair treatment and choose what needs to change.

Jurisdiction and autonomy distinguish a person's right to decide or compel from the quality of the decision process. Giving a child more explanation cannot settle whether the teacher may require bodily contact. Treating the issues as properties of an event lets analysts identify several concerns at once: T-020-E01 combines an unverified allegation, retaliation, and a prior reputation. Adult intervention can itself introduce a fairness issue: in T-018-E01, a required hug addresses an insult dispute while raising autonomy and jurisdiction. For HCI and educational technology, the framework directs analysis toward the disputed treatment, who has heard and decided it, and what the intervention changes.

\textbf{Allocation} shares distributive justice\textquotesingle s concern with outcomes \citep{ref084}. Our boundary concerns competing entitlements or principles for distributing objects, turns, or attention. It helps analysts distinguish a claim to ownership from a request for equal shares, which can call for different responses.

\textbf{Procedure} draws on procedural and informational justice \citep{ref084}. We focus on opportunities to speak, checking, reasons, and review within a conflict event. This distinction identifies a missing hearing even when a participant\textquotesingle s complaint appears to concern only the eventual outcome.

\textbf{Jurisdiction} draws on developmental work on legitimate authority \citep{ref063,ref076}. We separate who may impose a decision from how that person reaches it. ``The teacher did not let me finish'' calls for a hearing; ``the teacher cannot require this bodily contact'' calls for checking authority and consent. More explanation alone would not resolve the latter.

\textbf{Accountability} connects conduct and harm to responsibility and repair in family-conflict research \citep{ref055}. We distinguish a child\textquotesingle s action from the grounds for blame and the proportionality of the response. An apology closes neither a disputed allegation nor a question about excessive punishment by itself.

\textbf{Autonomy} draws on personal-domain boundaries \citep{ref063}. We focus on control over one\textquotesingle s body, possessions, participation, and refusal. Deciding who should receive an object concerns allocation; deciding whether someone may force its surrender also concerns autonomy. The latter requires attention to boundaries alongside distribution.

\textbf{Recognition} overlaps interpersonal justice\textquotesingle s concern with respectful treatment \citep{ref084}, while including credibility and relational standing. Checking an allegation addresses procedure; repairing a reputation after correction addresses recognition. Keeping both visible helps analysts identify what remains unresolved after fact finding.

Study 2 answers RQ2 by showing how these concerns change with perspective and time. Seven linked child--caregiver pairs include agreement and different emphases. In T-020-E01, accusation, retaliation, and reputation accumulate into several unresolved concerns. A picture-book dispute shifts from allocation toward relational standing. In T-018-E01, the teacher's required hug introduces autonomy and jurisdiction issues while addressing the initial quarrel. Adult intervention thus becomes part of the conflict's trajectory: its success in ending a quarrel can coexist with a new problem about fair treatment. The literature synthesis and independent excerpt checks establish operational distinctions; applying them to reported events reveals these dynamic relations.

For HCI and educational technology, this framework makes children's experienced unfairness an explicit object of analysis alongside behavior and skill development \citep{ref051,ref080,ref035}. A researcher can audit which concerns a response resolves, leaves open, or creates, and whose perspective reveals them. Section~\ref{example-reframing-a-conflict-support-agent} applies this reasoning to concrete cases: an accusation calls for fact checking, a harmful label for recognition repair, and required contact for a consent and authority check. These distinctions give educators and technology designers a basis for choosing the next action and evaluating whether support addresses the child's experience, participation, and opportunities for development.

\subsection{The design implications recast conflict support as an event-oriented design problem}\label{the-design-implications-recast-conflict-support-as-an-event-oriented-design-problem}

The three propositions answer RQ3: conflict support should be designed around the event and its participants by asking what is disputed, who may act, and how the event changes. Fig.~\ref{fig:8} and \ref{app:fairness-traceability} trace each issue to its evidence.

The design framework connects child-conflict technology with sociotechnical and contestable-systems research. Existing systems focus on teaching or rehearsing skills [\citealp{ref030},~\texttt{L-040}; \citealp{ref050},~\texttt{L-061}; \citealp{ref060},~\texttt{L-092}], and few authors in the 25-report technology view described event sources, uncertainty, revision, or access controls. Sociotechnical research asks designers to keep institutional labor and power inside the system boundary \citep{ref023,ref059}. Research on contestable and accountable systems addresses explanation, challenge, provenance, and institutional responsibility \citep{ref028,ref074,ref081,ref001,ref038}. We apply these concerns to a changing child-conflict event. Later disclosure, adult handoff, or a propagated label can change the evidence and the action under consideration. We keep evidence and institutional authority separate: a child\textquotesingle s account can warrant attention and correction without transferring adult care or disciplinary duties to the child.

Researchers and practitioners can use the sequence to inspect an educational robot or conversational agent before deployment. A team can ask which concern is active, whose account supports it, which people need support or hold legitimate authority, and what would justify revision or reopening. These questions define evaluation criteria: researchers can test whether users identify sources, challenge information, route consequential actions to authorized people, and close records on an accountable basis \citep{ref002,ref061,ref029,ref044}. Detailed event histories may create surveillance, stigma, and work for teachers or families, so the amount retained must match the consequence \citep{ref043,ref014,ref078}.

\subsection{Professional judgment and the risks of intervention}\label{professional-judgment-and-the-risks-of-intervention}

Professional practice sets the limits of such technology: safety assessment, discipline, and referral remain with qualified adults (Table S19). For P1, child-bullying guidance puts immediate safety before inquiry, then calls for hearing children separately and gathering several accounts \citep{ref087}. An agent could preserve an allegation\textquotesingle s source while an adult checks what happened. It should not delay protection to complete that record. Family-mediation research also shows how adult intervention structures children\textquotesingle s negotiation opportunities \citep{ref062,ref065}.

For P2, guidance from the American School Counselor Association separates counseling support from administering discipline \citep{ref090}; Table S19 maps that distinction to routing requests in T-022-E01. StopBullying.gov advises professional referral when disclosure is difficult and warns against peer mediation under unequal power \citep{ref088}. Restorative-justice guidance adds preparation, trained facilitation, and voluntary participation \citep{ref086}. An agent could help someone reach an appropriate adult; local professionals must assess safety and willingness before mediation. The required hug in T-018-E01 shows why compliance alone cannot authorize reconciliation.

For P3, school-counseling confidentiality guidance distinguishes counseling notes from educational records and limits disclosure (Table S19). In T-024-E01, carrying an unresolved question to school review would not justify circulating the full account. An old allegation may affect credibility after correction, and sharing accounts may expose a child to retaliation. Designers should restrict access, support correction, and bound retention; a routine disagreement may need no persistent record. Protection must not wait for complete agreement or reconciliation. These sources inform design constraints; local practitioners determine disclosure, referral, and retention rules.

\section{Limitations}\label{limitations}

We used AI tools to assist literature screening and analysis, and to support writing and language editing. The human--AI division of work and checking procedures are described in Section 3 and supplementary Table S18. The technology findings concern the 25 reports meeting our direct-conflict technology criteria.

The residual search found no coherent seventh issue within these materials. Procedure and jurisdiction had weaker agreement than the other distinctions. Further corpora and design studies are needed to test the six-issue fairness framework\textquotesingle s boundaries and usefulness.

We interpret the interview findings within their mainland Chinese setting. Participants described subject teachers, homeroom teachers, caregivers, psychology teachers, and school leaders taking different roles in one event. Some children complied while disputing whether an adult had legitimate authority, consistent with work showing that young Chinese children distinguish authority by domain and setting \citep{ref076}. Participants\textquotesingle{} accounts show the local importance of family authority, school coordination, and home--school communication. Schools and families in other settings may use different arrangements for authority and repair.

Study 2 relies on voluntary retrospective accounts rather than observation. The shared event-reminder procedure, role-specific probes, and adult assistance may shape recall. The seven child--caregiver pairs provide within-event comparisons, with no school-professional counterpart; separate source records do not ensure independent elicitation or corroborated histories. Online and in-person child sessions and variable recording lengths offered different opportunities for elaboration. Incomplete demographics constrain geographic and socioeconomic interpretation.

\section{Conclusion}\label{conclusion}

Children's conflicts can be unfair in how they are handled as well as in what is distributed. The six-issue fairness framework connects established justice concepts with jurisdiction and autonomy to identify these problems. Applied to reviewed research and reported events, it distinguishes who is heard, who may decide, how responsibility and repair are assigned, and whose boundaries and standing are respected. The cases show how these issues overlap, shift, and arise through adult intervention.

The three design propositions translate these distinctions into questions for auditing conflict support: what remains disputed, who can support or authorize the next action, and what needs to be revisited as the event changes. Future studies can evaluate these directions through children's participation, the handling of disputed concerns, and risks of harm, surveillance, and workload.

\begin{acks}
This work was supported by the National Natural Science Foundation of China (NSFC) under Grant No. 62672313.
\end{acks}

\nocite{ref075,ref004,ref003,ref008,ref009}
\bibliographystyle{ACM-Reference-Format}
\bibliography{references}

\appendix
\renewcommand{\thesection}{Appendix~\Alph{section}}
\renewcommand{\thesubsection}{\Alph{section}.\arabic{subsection}}

\twocolumn[{
\setlength{\columnwidth}{\textwidth}
\section{Fairness definitions and evidence-to-design traceability}\label{app:fairness-traceability}

This appendix connects the framework's definitions to its evidence and use. It covers issue boundaries, the reasoning behind the design propositions, the evidence links in Fig.~\ref{fig:8}, and case-based application. Table S19 identifies the professional sources behind the normative constraints.

\subsection{Distinguishing the issue under dispute}

Fairness analysis starts by identifying what treatment is disputed. Table~\ref{tab:fairness-definitions} pairs each definition with an inclusion boundary, a nearby counterexample, and representative conceptual sources. These distinctions lead to different follow-up questions: procedure concerns whether a claim was heard and checked; jurisdiction concerns whether the person making the decision had the authority to do so.

The frequency counts use the 91 fairness-view reports; conceptual sources can also come from the other views. L-069 belongs to the adult-response/support view and informs the autonomy definition and allocation-related design reasoning, but is not counted in the fairness view.

Several issues can be present in one event. In the reported teacher-directed hug (T-018-E01), jurisdiction concerns the teacher's authority to require contact, while autonomy concerns the child's willingness to participate. The framework keeps both questions visible.

\begin{table}[H]
\small
\setlength{\tabcolsep}{3pt}
\renewcommand{\arraystretch}{1.12}
\caption{Definitions, boundaries, and representative conceptual sources for the six fairness issues.}
\label{tab:fairness-definitions}
\Description{Six fairness issues are compared by core meaning, inclusion boundary, primary handling mode, counterexample, and representative conceptual sources.}
\begin{tabular}{@{}>{\raggedright\arraybackslash}p{0.105\linewidth}>{\raggedright\arraybackslash}p{0.175\linewidth}>{\raggedright\arraybackslash}p{0.180\linewidth}>{\raggedright\arraybackslash}p{0.150\linewidth}>{\raggedright\arraybackslash}p{0.180\linewidth}>{\raggedright\arraybackslash}p{0.150\linewidth}@{}}
\toprule
\textbf{Fairness issue} & \textbf{Core meaning} & \textbf{Inclusion boundary} & \textbf{Primary handling mode} & \textbf{Typical counterexample} & \textbf{Conceptual sources} \\
\midrule
Allocation & Distribution of resources, opportunity, time, attention, or outcomes & A scarce object or differential treatment with an identifiable allocation principle & Explain principle and negotiate allocation & Generic unhappiness without a distributive object or comparison & \citep{ref011} \texttt{L-101}; \citep{app_L106} \texttt{L-106}; \citep{app_L015} \texttt{L-015} \\
\addlinespace[3pt]
Procedure & Whether people were heard, evidence checked, reasons explained, and review available & Voice, fact checking, reason, or appeal is at issue & Fact checking and procedural review & Negotiation failed but no procedural omission & \citep{ref070} \texttt{L-001}; \citep{ref064} \texttt{L-079}; \citep{app_L006} \texttt{L-006} \\
\addlinespace[3pt]
Jurisdiction & Who may make, interpret, enforce, or override a rule & Authority scope or rule applicability is contested & Explain rule and confirm authority & Adult presence or implementation of an established safety rule alone & \citep{app_L004} \texttt{L-004}; \citep{ref075} \texttt{L-013}; \citep{app_L003} \texttt{L-003} \\
\addlinespace[3pt]
Accountability & Who caused which consequences and whether apology, repair, or sanction is proportionate & An action--harm--responsibility--repair chain is present & Proportionality deliberation and repair decision & A body/property boundary is crossed but responsibility is not yet adjudicated & \citep{ref055} \texttt{L-091}; \citep{app_L111} \texttt{L-111}; \citep{app_L112} \texttt{L-112} \\
\addlinespace[3pt]
Autonomy & Whether bodily, property, spatial, refusal, and exit boundaries are respected & Use, refusal, consent, or exit rights are implicated & Confirm consent, boundary, and safety & Difference of opinion without consent or boundary issue & \citep{ref057} \texttt{L-069}; \citep{ref075} \texttt{L-013}; \citep{ref070} \texttt{L-001} \\
\addlinespace[3pt]
Recognition & Whether someone is believed, respected, and treated as an equal relational member & Stigma, exclusion, disbelief, or damaged standing appears & Relational repair and record correction & Generic anger, sadness, or one disagreement & \citep{app_L077} \texttt{L-077}; \citep{ref013} \texttt{L-016}; \citep{app_L012} \texttt{L-012} \\
\bottomrule
\end{tabular}
\end{table}
}]

\twocolumn[{
\setlength{\columnwidth}{\textwidth}
\noindent\textbf{Appendix A: Fairness definitions and evidence-to-design traceability}\par
\subsection{Connecting findings to design choices}

Table~\ref{tab:evidence-design-ledger} shows how the two studies inform each design choice. The literature column identifies the reviewed pattern; the interview column shows the circumstances in which that pattern matters during a conflict. The normative column identifies the professional or institutional responsibilities that shape the proposed action.

For source-linked revisability, limited reporting of source traceability in the technology review and the disputed accusation in T-020-E01 motivate checking where an allegation came from before recommending an apology. Role separation and reopenable handling follow the same evidence-to-action structure.

\begin{table}[H]
\small
\setlength{\tabcolsep}{3pt}
\renewcommand{\arraystretch}{1.12}
\caption{Evidence supporting the design propositions and their operational elements.}
\label{tab:evidence-design-ledger}
\Description{Six rows connect the framework and design elements to literature evidence, interview events, normative or institutional input, and the resulting design claims.}
\begin{tabular}{@{}>{\raggedright\arraybackslash}p{0.150\linewidth}>{\raggedright\arraybackslash}p{0.220\linewidth}>{\raggedright\arraybackslash}p{0.210\linewidth}>{\raggedright\arraybackslash}p{0.150\linewidth}>{\raggedright\arraybackslash}p{0.220\linewidth}@{}}
\toprule
\textbf{Proposition or operational element} & \textbf{Literature evidence} & \textbf{Interview evidence} & \textbf{Normative or institutional input} & \textbf{Resulting claim and status} \\
\midrule
Six fairness-issue fields (including unknown values) & Within the 91 fairness-view reports, six overlapping issues recur; definitions and conceptual sources appear in Table~\ref{tab:fairness-definitions} as \texttt{L-} sources & Retrospective accounts illustrate issues that overlap, shift, or follow adult handling (T-018-E01; T-020-E01) & None required to identify the questions & Use the six named issues as revisable analytic prompts and retain an open residual value; do not treat them as a verdict or mandatory form \\
\addlinespace[3pt]
Source-linked revisability & Two of 25 technologies describe source traceability and observation--inference separation (L-018 \citep{ref077}; L-204 \citep{ref082}) & Children distinguish compliance from agreement and supply relational meanings; delayed disclosure, handoff, and record propagation alter events (C-25-E01; T-020-E01; T-024-E01) & Data minimization and lawful access/retention & When consequential recording is needed, make relevant source, evidential status, unknowns, and revision inspectable; downstream benefit remains untested \\
\addlinespace[3pt]
Role- and action-specific separation & Twenty-three of 25 reports primarily target children’s skills or behavior; one report implements differentiated system-advice and child-decision roles (L-092 \citep{ref060}) & The observable actor, duty bearer, support recipient, proposer, and final decider can separate within events (C-25-E01; T-022-E01; T-025-E01) & School role, safeguarding duty, and lawful decision authority & Connect evidence and permission per consequential action rather than to one globally responsible actor; usability remains untested \\
\addlinespace[3pt]
Proportionate recording and reopenable handling & Outcomes and primary timing concentrate on competence, indirect behavior, and simulation; no report primarily centers post-conflict work among the 25 technologies & P-17 describes strategies discussed in reflection but unavailable during conflict (Section 5.2.3); delayed action and disclosure can reopen events (P-29-E01; P-32-E01; T-024-E01) & Safety obligations and local institutional or legal rules constrain timing and records & Minimize records by default, preserve human authority, and permit authorized reopening; optimal workflow remains untested \\
\addlinespace[3pt]
Illustrative A--D risk routing & Direct-conflict literature distinguishes intervention settings but does not supply a universal safety taxonomy & Study 2 contains symmetric disputes, injury, repeated victimization, coercion, and adult-created boundary harms & Child protection, mandatory reporting, and local thresholds & Candidate operationalization only: protection precedes symmetric mediation in C/D; categories and thresholds require local evaluation \\
\addlinespace[3pt]
Illustrative L0--L3 record tiers and workspaces & Direct-conflict technologies vary in event coupling and primary timing; none of the 25 reports describes child objection, revision history, or access/propagation constraints under the coding criteria & Ordinary disputes, home--school handoff, reputational carryover, and institutional continuation create different recording needs & Proportionality, least privilege, appeal, expiry, and applicable law & Candidate operationalization only: demonstrates how minimization and reopening could be implemented; no optimal mapping or effectiveness is claimed \\
\bottomrule
\end{tabular}
\end{table}
}]

\twocolumn[{
\setlength{\columnwidth}{\textwidth}
\noindent\textbf{Appendix A: Fairness definitions and evidence-to-design traceability}\par
\subsection{Reading the issue-by-proposition evidence map}

Table~\ref{tab:issue-proposition-evidence} supplies the source links behind Fig.~\ref{fig:8}. Read across a row to follow one fairness issue through the three design questions: identifying the dispute and its source (P1), separating support from action and decision authority (P2), and revisiting the event as information changes (P3).

An \texttt{L-} identifier denotes a reviewed report. \texttt{C-}, \texttt{P-}, and \texttt{T-} identifiers denote child, caregiver, and school-professional events. The links distinguish observed issues from design reasoning. T-025-E01 is coded Allocation and Recognition. Its teacher account informs the P2 question of who may decide; P3 extends that question into a proposed review when authority changes, rather than documenting an observed authority dispute or handoff. In Table 4, P-17 without an event suffix identifies an interview-level reflection (Section 5.2.3).

\begin{table}[H]
\small
\setlength{\tabcolsep}{3pt}
\renewcommand{\arraystretch}{1.12}
\caption{Evidence key for the six fairness issues across propositions P1--P3 (Fig.~\ref{fig:8}).}
\label{tab:issue-proposition-evidence}
\Description{Each fairness issue is linked to literature and interview-event identifiers for each of the three design propositions.}
\begin{tabular}{@{}>{\raggedright\arraybackslash}p{0.120\linewidth}>{\raggedright\arraybackslash}p{0.280\linewidth}>{\raggedright\arraybackslash}p{0.280\linewidth}>{\raggedright\arraybackslash}p{0.280\linewidth}@{}}
\toprule
\textbf{Fairness issue} & \textbf{P1: recognize fairness issues before recommending responses} & \textbf{P2: separate action, responsibility, support, and authority} & \textbf{P3: support changing conflict trajectories} \\
\midrule
Allocation & L-069 \citep{ref057} · C-25-E01 & L-069 \citep{ref057} · C-25-E01; T-025-E01 & L-069 \citep{ref057} · T-025-E01 \\
\addlinespace[3pt]
Procedure & L-001 \citep{ref070} · T-020-E01 & L-001 \citep{ref070} · T-020-E01 & L-001 \citep{ref070} · T-020-E01 \\
\addlinespace[3pt]
Jurisdiction & L-013 \citep{ref075} · T-018-E01 & L-013 \citep{ref075} · T-018-E01; T-025-E01 & L-013 \citep{ref075} · T-025-E01 \\
\addlinespace[3pt]
Accountability & L-091 \citep{ref055} · T-020-E01; T-022-E01 & L-091 \citep{ref055} · T-022-E01 & L-091 \citep{ref055} · T-022-E01 \\
\addlinespace[3pt]
Autonomy & L-079 \citep{ref064} · C-36-E01; T-018-E01 & L-079 \citep{ref064} · C-36-E01; T-018-E01 & L-079 \citep{ref064} · T-018-E01 \\
\addlinespace[3pt]
Recognition & L-016 \citep{ref013} · T-020-E01 & L-016 \citep{ref013} · C-25-E01; T-020-E01 & L-016 \citep{ref013} · T-020-E01 \\
\bottomrule
\end{tabular}
\end{table}
}]

\twocolumn[{
\setlength{\columnwidth}{\textwidth}
\noindent\textbf{Appendix A: Fairness definitions and evidence-to-design traceability}\par
\subsection{Applying the framework to reported conflicts}

Table~\ref{tab:fairness-case-applications} applies all six distinctions to reported cases and connects each to a proposed follow-up. In C-25-E01, the gift dispute raises both allocation and recognition: the expected distribution principle matters alongside the child's sense of being less valued. The first calls for clarifying the gift principle; the second calls for addressing the child's relational concern.

In T-020-E01, checking the initial allegation and considering responsibility for the later book throwing are separate tasks. Keeping procedure and accountability distinct helps identify what needs to be established before deciding on repair.

\begin{table}[H]
\small
\setlength{\tabcolsep}{3pt}
\renewcommand{\arraystretch}{1.12}
\caption{Case-based application of the six fairness issues and proposed follow-up actions.}
\label{tab:fairness-case-applications}
\Description{Six fairness issues are applied to reported cases, showing what a behavior- or outcome-only summary misses and what follow-up the authors propose.}
\begin{tabular}{@{}>{\raggedright\arraybackslash}p{0.120\linewidth}>{\raggedright\arraybackslash}p{0.280\linewidth}>{\raggedright\arraybackslash}p{0.280\linewidth}>{\raggedright\arraybackslash}p{0.280\linewidth}@{}}
\toprule
\textbf{Fairness issue} & \textbf{Reported case evidence} & \textbf{What a behavior- or outcome-only summary misses} & \textbf{Proposed next action} \\
\midrule
Allocation & C-25-E01: sisters dispute the handmade book to be given after better books are reserved for classmates & The distribution principle and the child's comparative claim & Ask what principle each sister expects to govern the gift \\
\addlinespace[3pt]
Procedure & T-020-E01: the teacher reports an accusation, repeated denial and subsequent book throwing & Whether anyone checked the initial allegation or heard the child's account & Seek the child's account and check the allegation before recommending a response \\
\addlinespace[3pt]
Jurisdiction & T-018-E01: a teacher requires a hug to reconcile children & Whether the teacher is entitled to require bodily contact & Review the scope of authority and offer a voluntary form of repair \\
\addlinespace[3pt]
Accountability & T-020-E01: the child throws a book after repeated accusations & Responsibility for retaliation remains distinct from the truth of the allegation & Examine the retaliatory act and proportionate repair separately from fact checking \\
\addlinespace[3pt]
Autonomy & T-018-E01: the quarrel stops after a teacher-directed hug & Compliance leaves the question of willing participation unresolved & Ask about willingness and provide a way to refuse contact \\
\addlinespace[3pt]
Recognition & C-25-E01: the child describes being less important than a classmate & The relationship comparison that makes the gift hurtful & Address the child's relational concern alongside the allocation principle \\
\bottomrule
\end{tabular}
\end{table}
}]

\end{document}